\documentclass[letterpaper]{article}

\usepackage[T1]{fontenc}

\usepackage{geometry}
\usepackage{setspace}

\usepackage[style = chem-acs, autocite = superscript, articletitle=true]{biblatex}

\usepackage{graphicx}
\usepackage{float}
\newfloat{scheme}{htbp}{los}
\floatname{scheme}{Scheme}
\floatname{chart}{Chart}
\newfloat{graph}{htbp}{loh}

\usepackage{chemformula} %
\usepackage[version = 4]{mhchem} %

\newcommand*{\mat}[1]{\mathsf{#1}}

\usepackage{pdflscape}
\usepackage{afterpage}
\usepackage{amsmath}
\usepackage{hyperref}
\usepackage{bm}
\usepackage{booktabs}
\usepackage[symbol]{footmisc}

\usepackage{mycommands}

\usepackage[normalem]{ulem}
\usepackage{cancel}
\usepackage{xparse}
\NewDocumentCommand{\redold}{m}{\ifmmode\cancel{#1}\else\sout{#1}\fi}
\RenewDocumentCommand{\red}{m g}{%
  \IfNoValueTF{#2}{{\color{red}#1}}{{\color{red}%
    \if\relax\detokenize{#1}\relax\else\redold{#1}%
      \if\relax\detokenize{#2}\relax\else\ifmmode\,\else\ \fi\fi\fi#2}}}
\RenewDocumentCommand{\blue}{m g}{%
  \IfNoValueTF{#2}{{\color{blue}#1}}{{\color{blue}%
    \if\relax\detokenize{#1}\relax\else\redold{#1}%
      \if\relax\detokenize{#2}\relax\else\ifmmode\,\else\ \fi\fi\fi#2}}}

\usepackage{authblk}
\author{Hannes Hoppe*}
\author{Jeremy O. Richardson*}
\affil{Institute of Molecular Physical Science, ETH Zurich, 8093 Zurich, Switzerland}

\title{Mixed Quantum--Classical Approach to Anharmonic Vibrational Frequencies}
\date{*Email: hannes.hoppe@phys.chem.ethz.ch, jeremy.richardson@phys.chem.ethz.ch}

\begin{document}

\maketitle

\begin{abstract}
\noindent
We present a method for computing anharmonic vibrational frequencies of molecules by partitioning the degrees of freedom
such that one set (typically those corresponding to a hydrogen atom) is treated as a quantum subsystem, while the remaining coordinates form a classical environment.
Written in the adiabatic basis of the quantum subsystem, the molecular Hamiltonian takes the form of a nonadiabatic problem with first- and second-order derivative couplings between the localized vibrational states.
The solution of the coupled problem is facilitated by mapping these states using bosonic ladder operators, which yields a new Hamiltonian that can be solved with systematically improvable accuracy.
At the lowest level, the harmonic approximation to the mapped Hamiltonian can be solved analytically and %
provides %
a reformulation of
the vibrational extension of the nuclear--electronic orbital~(NEO) approach.
However, in our framework, anharmonicities and rovibrational couplings can be treated perturbatively, similarly to second-order vibrational perturbation theory~(VPT2).
For \ce{HCN}, \ce{FHF-}, \ce{CHF3} and \ce{CHD3}, the perturbative extension reproduces the exact fundamentals with mean absolute errors of 1 to 5~cm$^{-1}$.
It also captures the strongly anharmonic proton stretch of \ce{FHF-}, for which conventional VPT2 fails dramatically, and gives reasonable results for the more difficult problem of \ce{(HF)2} with a significant improvement over the harmonic approximation.
In this work, numerically exact quantum mechanics on an \textit{ab initio} potential energy surface is used to solve the eigenproblem of the quantum subsystem.
However, in principle, the approach could be implemented using NEO for the underlying description of the quantum subsystem.
\end{abstract}

\section{Introduction}

Accurate vibrational frequencies and zero-point energies are among the most sought-after molecular properties. 
This is mainly due to their importance across many subfields of chemistry such as spectroscopy\autocite{herzberg1945, BrightWilsonBook}, thermodynamics\autocite{mcquarrie2000,tajti2004} and reaction rate theory\autocite{truhlar1996}.
The standard route to calculate these frequencies is to first apply the Born--Oppenheimer~(BO) approximation, locate a stationary point on the resulting potential energy surface~(PES), and diagonalize the Hessian at this geometry.
The limitations of this approach are well known, %
in particular for the high-frequency modes involving the vibrations of light atoms, which show stronger quantum effects.\autocite{sibert2023}

Second-order vibrational perturbation theory~(VPT2)\autocite{nielsen1951,mills1972,barone2005} improves on the harmonic approximation by employing cubic and quartic force constants.
However, it relies on a perturbative expansion and thus becomes unreliable for strongly anharmonic and large-amplitude motions\autocite{hoja2024}, in particular for hydrogen atoms in strong hydrogen bonds\autocite{hansen2021,ma2025,zhang2023}, and requires a careful treatment of resonances\autocite{barone2013,franke2021,yang2022}.
Variational methods such as vibrational configuration interaction~(VCI)\autocite{bowman2003,bowman2008} or the multiconfigurational time-dependent Hartree~(MCTDH)\autocite{beck2000,meyer2003,manthe2017,hoppe2024,larsson2025,hoppe2026} family formally overcome these limitations, but the numerical effort typically scales steeply with the number of degrees of freedom of the system.

An alternative framework %
treats the light hydrogen atoms explicitly quantum mechanically, whereas
the heavier nuclei are described classically in an averaged field of the hydrogen atoms, similar to how the nuclei and electrons are separated in the BO approximation. %
One way to do this is to solve for the quantum states of the hydrogen atoms together with the electrons, as in the nuclear--electronic orbital~(NEO) approach,\autocite{webb2002,hammesschiffer2021}
typically within the formalism of multi-component density-functional theory (DFT) or its time-dependent version (TDDFT).\autocite{pavosevic2020}
Extensions of this method,
called NEO(V)\autocite{yang2019,culpitt2019} and its constrained variant cNEO(V),\autocite{xu2020,xu2021}
have been proposed to calculate vibrational frequencies.
Although they take the quantum nature of the light nuclei into account,
both NEO(V) and cNEO(V) rely on a harmonic approximation for the classical coordinates.
One route to include anharmonicity within the NEO framework is to propagate real-time NEO-TDDFT along quasiclassical Ehrenfest trajectories\autocite{aieta2026} or other extensions of trajectory-based semiclassical approaches to vibrational spectroscopy.\autocite{diliberto2018,conte2024}
However, these methods require carefully chosen initial conditions, may suffer from zero-point energy leakage or numerical instabilities,
and the %
vibrational frequencies have to be extracted from simulated spectra rather than obtained directly as energy differences, making assignment more difficult.
Another approach uses an empirically found relationship to predict the frequency shift of an \ce{O-H} stretch in a molecular complex relative to an isolated molecule,
based on the expectation value of the bond length computed by NEO-DFT\autocite{gimferrer2025}.
Beyond spectroscopy, NEO has been applied to thermochemistry,\autocite{schneider2021,yoo2025} hydrogen on surfaces\autocite{smith2025,chen2025}, ultrafast proton transfer,\autocite{xu2023first} and hydrogen tunneling\autocite{paenurk2026,paenurk2027}.

In this work, we take the idea underlying NEO(V) a step further and go beyond the harmonic approximation. 
This is achieved by first partitioning the nuclei into a quantum subsystem, typically containing a single hydrogen atom, and a classical environment formed by the remaining nuclei~(later denoted as $q$- and $Q$-space for generality) and solving the quantum subsystem exactly %
to transform the full Hamiltonian into the adiabatic representation.
In principle, the required energies and nonadiabatic couplings could also be obtained from NEO\@.
However, in our implementation, the electrons and the quantum nuclei do not have to be treated on the same footing.
Instead, the BO approximation is used for the electrons, %
and the quantum nuclei are described by vibrational eigenstates on the resulting PES,
such that the theory derived here can be investigated separately from the technical aspects of the NEO approach, which requires constructing specialized nuclear basis sets \autocite{yu2020development} and treating the strong electron--proton correlation \autocite{brorsen2018alternative}.
The coupling to the remaining nuclei enters through the dependence of the eigenenergies on $Q$ and through nonadiabatic couplings between these eigenstates, whereas NEO(V) describes the response through the expectation value of the proton position.
The resulting nonadiabatic Hamiltonian is mapped using bosonic creation and annihilation operators.
This mapping allows for a systematic treatment similar to the quantum--classical description of multiple electronic states,\autocite{Meyer1979nonadiabatic,stock1997,Miller2009mapping} and leads to equations that are easy to interpret and implement, forming the method we call ``Nonadiabatic Oscillator-based Vibrational Analysis''~(NOVA)\@.
This method can then be systematically extended %
by a perturbative scheme similar to VPT2, to give NOV(PT2), which greatly increases the overall accuracy to within a few wavenumbers of the fully quantum benchmark in most cases.
This perturbative treatment also allows for including rovibrational effects via the Watson Hamiltonian\autocite{watson1968}.

The outline of the article is as follows: in Section~\ref{sec:theory} we derive the required theory for NOVA and NOV(PT2) before demonstrating the approach on two model systems.
Next, we apply the methods to a set of molecules in Section~\ref{sec:application} and discuss the results in Section~\ref{sec:results}.
Finally, we conclude and give an outlook in Section~\ref{sec:conclusions}.

\section{Derivation of the theory}
\label{sec:theory}
\subsection{Nonadiabatic Oscillator-based Vibrational Analysis~(NOVA)}
\subsubsection{Case of a single quantum mode}
\label{sec:novasd}

The first system we consider is a two-dimensional coupled harmonic model proposed by Tully and coworkers,\autocite{kohen1998,tully2023}
\begin{align}
	\hat{H} = \frac{\hat{P}^2}{2M} + \frac{\hat{p}^2}{2m} + V_0 + \half k_{QQ} \hat{Q}^2 + \half k_{qq} \hat{q}^2 + \half k_{qQ} (\hat{q} - \hat{Q})^2 \label{eq:tullyproblem}
\end{align}
with $m=1\,\mathrm{amu}$, $M=12\,\mathrm{amu}$, an arbitrary energy shift $V_0$,
and force constants in $\mathrm{kJ}\,\mathrm{mol}^{-1}\,\text{\AA}^{-2}$ of
$k_{QQ} = 14\,800$, $k_{qq} = 200$, and $k_{qQ} = 1200$.
The momentum operators $\hat P$, $\hat p$ are conjugate to the position operators $\hat Q$, $\hat q$.
In principle, this quadratic Hamiltonian can be trivially diagonalized using a normal-mode transformation
to obtain the exact frequencies, %
which provide the first benchmark against which our new theory will be tested.

We wish to derive an alternative method based on a mixed quantum--classical approach,
for which we first rewrite the Hamiltonian in the form
\begin{align} \label{eq:hamiltonian}
	\hat{H} = \frac{\hat{P}^2}{2M} + \hat{H}_0(Q)
\end{align}
where $\hat{H}_0(Q)$ includes the kinetic energy of the $q$ mode as well as all potential terms from \eqn{eq:tullyproblem}.
The $q$-mode forms the quantum subsystem, or $q$-space, and the $Q$-mode the classical environment, or $Q$-space.
Next, we follow an approach similar to that used for the standard nonadiabatic treatment of systems beyond the Born--Oppenheimer approximation.\autocite{Cederbaum2004CI}
The time-independent Schrödinger equation for the quantum subsystem is
\begin{align}
	\hat{H}_0(Q) \psi_j(q;Q) = \varepsilon_j(Q) \psi_j(q;Q)\label{eq:quantumproblem}
\end{align}
and, in this adiabatic basis, the matrix elements of the total Hamiltonian are
\begin{align}
	\braket{\psi_i|\hat{H}|\psi_j} &= \frac{\hat{P}^2}{2M} \delta_{ij} - \iu \hbar \frac{d_{ij}(Q)\cdot\hat{P}+\hat{P}\cdot d_{ij}(Q)}{2M} - \hbar^2\frac{D_{ij}(Q)+D^*_{ji}(Q)}{4M} + \varepsilon_j(Q)\delta_{ij} \label{eq:harmworking}
\end{align}
where $d_{ij}(Q) = \braket{\psi_i|\grad_Q|\psi_j}$ and $D_{ij}(Q) = \braket{\psi_i|\grad_Q^2|\psi_j}$ are the first- and second-order nonadiabatic couplings~(NACs), and the braket notation refers to integration over the $q$-space.
For real-valued wavefunctions $\psi_j(q;Q)$, which is the common case, both couplings are purely real with antisymmetric relations $d_{ij}=-d_{ji}$ such that $d_{jj}=0$.

Equation~\eqref{eq:harmworking} is the standard nuclear Hamiltonian in the adiabatic basis,\autocite{Cederbaum2004CI} although it is commonly written with the couplings in the unsymmetrized form $-\frac{\hbar^2}{2M}\left(2d_{ij}\cdot\grad_Q + D_{ij}\right)$.
The two forms are identical because the anti-Hermitian part of $D_{ij}$ is $\frac12(D_{ij}-D^*_{ji})=\grad_Q\cdot d_{ij}$, which cancels against the commutator from reordering $d_{ij}$ and $\hat P$.
The advantage of the symmetrized form that we use is that each coupling term is Hermitian on its own. %
Note that, for $Q$-independent $d_{ij}$, as in the coupled harmonic problem, $D_{ij}$ is already Hermitian.

\begin{table}
\caption{Energy eigenvalues and nonadiabatic coupling matrix elements for the coupled harmonic problem of Eq.~\eqref{eq:tullyproblem}.
Matrix elements not listed or related by symmetry are exactly zero.
The last column gives the leading order in $\hbar$.}
\label{tab:harmonicconstants}
\centering
\begin{tabular}{ccc}
\toprule
Quantity & Value & order in $\hbar$ \\\midrule
  $\omega_q$            & $\sqrt{(k_{qq}+k_{qQ})/m}$                              & $\hbar^0$     \\
  $\kappa$              & $k_{qQ}/(k_{qq}+k_{qQ})$                                & $\hbar^0$     \\
  $K_{00}$              & $k_{QQ} + \kappa k_{qq}$                                & $\hbar^0$     \\
  $\varepsilon_j(Q)$    & $V_0 + \hbar\omega_q\,(j+\tfrac12) + \tfrac12 K_{00} Q^2$     & $\hbar^0$ \\ %
  $d_{j,j+1}$           & $-\kappa\sqrt{j+1}\,\sqrt{m\omega_q/2\hbar}$            & $\hbar^{-1/2}$     \\
  $D_{j,j}$             & $-\kappa^2\,(2j+1)\,m\omega_q/2\hbar$                   & $\hbar^{-1}$     \\
  $D_{j,j+2}$           & $\kappa^2\sqrt{(j+1)(j+2)}\,m\omega_q/2\hbar$           & $\hbar^{-1}$     \\
\bottomrule
\end{tabular}
\end{table}

The energy levels and their couplings %
can be mapped onto a bosonic ladder using
\begin{subequations}
\begin{eqnarray}
    \sum_{j}\vert\psi_j\rangle\varepsilon_j\langle\psi_j\vert\ &\mapsto& \varepsilon_0 +\Delta\varepsilon\hat a^\dagger\hat a\\
    \sum_{i,j}\vert\psi_i\rangle d_{ij} \langle\psi_j\vert\ &\mapsto& d_{01}(\hat a-\hat a^\dagger)\\
    \sum_{i,j}\vert\psi_i\rangle \frac{D_{ij}+D^*_{ji}}{2} \langle\psi_j\vert\ &\mapsto& D_{00}+ \Delta D\hat a^\dagger\hat a-\frac{\Delta D}{2}(\hat a^\dagger\hat a^\dagger+\hat a \hat a)\label{eq:secondD}
\end{eqnarray}
\end{subequations}
where $\hat a^\dagger$ and $\hat a$ are the creation and annihilation operators, $\Delta\varepsilon(Q)=\varepsilon_1(Q)-\varepsilon_0(Q)$ is the excitation energy,
$D_{00}(Q)$ is the analog of the diagonal Born--Oppenheimer correction,
and $\Delta D(Q)=D_{11}(Q)-D_{00}(Q)$. %
The creation and annihilation operators act on the bosonic Fock states $\vert j\rangle$ as
\begin{equation}
    \hat a\vert j\rangle=\sqrt{j}\,\vert j-1\rangle,\quad\hat a^\dagger\vert j\rangle=\sqrt{j+1}\,\vert j+1\rangle
\end{equation}
Using these relations, the Hamiltonian is given as
\begin{multline}
	\hat{\mathcal{H}} = \frac{\hat{P}^2}{2M} - \hbar^2 \frac{D_{00}(Q)}{2M} + \varepsilon_0(Q)
	+ \left(\Delta\varepsilon(Q) - \hbar^2\frac{\Delta D(Q)}{2M}\right)\hat{a}^\dagger\hat{a}
	- \iu\hbar \frac{d_{01}(Q)\cdot\hat{P}+\hat{P}\cdot d_{01}(Q)}{2M}(\hat{a}-\hat{a}^\dagger)
	\\ + \hbar^2\frac{\Delta D(Q)}{4M}\left(\hat{a}^\dagger\hat{a}^\dagger+\hat{a}\hat{a}\right)
\end{multline}

In this way, although we only require information on the ground and first excited states, the creation and annihilation operators implicitly account for the infinite ladder of states.
For the harmonic system, whose energies and couplings are given in Table~\ref{tab:harmonicconstants},
the mapping is exact, as it recovers the recursion relations between the energies and couplings of higher levels, i.e., $\braket{\psi_i|\hat{H}|\psi_j}=\braket{i|\hat{\mathcal{H}}|j}$.
However, for an anharmonic quantum subsystem, for which the energy levels are not evenly spaced, the mapping neglects further normal-ordered terms, e.g., $\frac12(\varepsilon_2-2\varepsilon_1+\varepsilon_0)\hat a^\dagger\hat a^\dagger\hat a\hat a$ and couplings to the overtone such as $d_{02}$, which vanish for a harmonic oscillator. %
In principle, these extra terms could be included in the perturbative treatment of NOV(PT2) in Sec.~\ref{sec:novpt2}, at the cost of computing higher excited states.
However, we choose to neglect them here, as %
we expect them to mainly influence the overtones and hot bands, whereas our focus is on the fundamental excitations.
An exception occurs in the presence of Fermi resonances, in which a fundamental is close in energy to an overtone of the quantum subsystem and mixes with it, so that the couplings to the overtone are also required to correctly obtain the shift of the fundamental, as discussed in Sec.~\ref{sec:results}.

Following a similar idea to the Meyer--Miller--Stock--Thoss~(MMST) mapping,\autocite{Meyer1979nonadiabatic,stock1997} we express the creation and annihilation operators in terms of the position and momentum operators of a fictitious harmonic oscillator, $\hat{a} = (\hat{q} + \iu\hat{p}) / \sqrt{2\hbar}$ and $\hat{a}^\dagger = (\hat{q} - \iu\hat{p}) / \sqrt{2\hbar}$, which yields
\begin{multline}
	\hat{\mathcal{H}} = \frac{\hat{P}^2}{2M} - \hbar^2 \frac{D_{00}(Q)}{2M} + \varepsilon_0(Q) 
	+ \frac{\Delta\varepsilon(Q)}{\hbar}\,\frac{\hat p^2+\hat q^2-\hbar}{2}
	- \hbar\frac{\Delta D(Q)}{2M}\left(\hat p^2-\frac{\hbar}{2}\right)
	+ \sqrt{2\hbar}\,\frac{d_{01}(Q)\cdot\hat{P}+\hat{P}\cdot d_{01}(Q)}{2M}\,\hat p\label{eq:workingeq}
\end{multline}
In contrast to the MMST mapping, in which each electronic state is represented by the singly excited state of its corresponding harmonic oscillator, the vibrational states $\ket{\psi_j}$ are here mapped onto the ground and excited states $\ket{j}$ of a single bosonic ladder.
Note that although the symbols $\hat p$ and $\hat q$ are reused, they now denote the mapped variables rather than the original quantities in Eq.~\eqref{eq:tullyproblem}.

We define a new Hamiltonian $\mathcal{\hat H}^{(0)}$ by expanding $\varepsilon_0(Q)$ around its minimum $Q_0$ up to second order, approximating $\Delta\varepsilon$, $D_{00}$, $d_{01}$, and $\Delta D$ to zeroth order, and dropping constant terms.
As shown in the Appendix, this retains the terms of order $\hbar$ in Eq.~\eqref{eq:workingeq}, whereas the derivatives of $\Delta\varepsilon$, $D_{00}$, $d_{01}$, and $\Delta D$ are of higher order (Table~\ref{tab:ptorders}) and enter only in NOV(PT2).
The resulting Hamiltonian is quadratic with couplings between $\hat{p}$ and $\hat{P}$,
\begin{equation}
    \mathcal{\hat H}^{(0)}=\frac{1}{2}\begin{pmatrix} \hat p & \hat P\end{pmatrix}\mat{A} \begin{pmatrix}\hat p \\ \hat P\end{pmatrix} +\frac{1}{2}\begin{pmatrix} \hat q & \hat Q - Q_0\end{pmatrix}\mat{B} \begin{pmatrix}\hat q \\ \hat Q - Q_0\end{pmatrix}
\end{equation}
with
\begin{equation}
    \mat A = \begin{pmatrix} \frac{\Delta\varepsilon}{\hbar}-\hbar\frac{\Delta D}{M} & \sqrt{2\hbar}\frac{d_{01}}{M} \\ \sqrt{2\hbar}\frac{d_{01}}{M} & \frac{1}{M} \end{pmatrix},\qquad \mat B=\begin{pmatrix}\Delta\varepsilon/\hbar & 0 \\ 0 & K_{00}\end{pmatrix}\label{eq:defMats}
\end{equation}
where all quantities are evaluated at $Q_0$ and $K_{00}=\partial^2\varepsilon_0/\partial Q^2\vert_{Q_0}$.
By diagonalizing $\mat{A}=\mat V\mat\Lambda\mat V^T$, a new set of momentum operators $\mathbf{\hat\Pi}=\mat\Lambda^{1/2}\mat V^T\cdot (\hat p,\hat P)^T$ is obtained.
Similarly, the corresponding coordinate operators are given by $\hat{\bm{\xi}}=\mat\Lambda^{-1/2}\mat V^T\cdot(\hat q,\hat Q-Q_0)^T$, yielding
 \begin{equation}
     \mathcal{\hat H}^{(0)}=\frac{1}{2}\mathbf{\hat\Pi}^T\mathbf{\hat\Pi}+\frac{1}{2}\hat{\bm{\xi}}^T\mat K\hat{\bm{\xi}}\label{eq:unperturbed}
\end{equation}
with $\mat{K} = \mat\Lambda^{1/2}\mat V^T \mat B\mat V\mat\Lambda^{1/2}$.
The squared frequencies $\{{\omega_\rho}^2\}$ of the system are the eigenvalues of $\mat K$, or equivalently to $\mat A\mat B$, which is similar and thus has the same spectrum.

Applying this approach to the test system given in Eq.~\eqref{eq:tullyproblem} reproduces the analytical solution perfectly, since the NOVA method is exact in the harmonic case by construction.
In particular, by coupling the quantum and classical modes together, it converts the excitation frequency $\omega_q=1986.4$\,cm$^{-1}$ and the classical oscillation frequency $\Omega=\sqrt{K_{00}/M}=1875.2$\,cm$^{-1}$
into the exact frequencies
$\omega_1=1694.4\,\mathrm{cm}^{-1}$ and $\omega_2=2198.3\,\mathrm{cm}^{-1}$.
In this way, the two normal modes of the system, $\hat{\bm{\eta}}=\mat S^T \hat{\bm\xi}$, obtained by diagonalizing $\mat K =\mat S\,\text{diag}(\omega_\rho^2)\,\mat S^T$, have a mixed character with contributions from both the quantum and classical degrees of freedom.

\subsubsection{Multi-Dimensional Generalization}
\label{sec:novamd}

The NOVA method is trivially generalized to multiple classical coordinates by upgrading $d_{01}(Q)$ to a vector and $K_{00}$ to a matrix. %
However, adding several quantum coordinates is slightly more subtle as it introduces new couplings.
Each fundamental of the $q$-space is assigned its own label $k$, with the excitation energy $\Delta\varepsilon_k=\varepsilon_k-\varepsilon_0$, the first-order NAC $d_{0k}$ to the ground state, and its own bosonic ladder with the operators $\hat q_k$ and $\hat p_k$.
The second-order couplings form the matrix $\Delta D_{kk'}=\bar{D}_{kk'}-\delta_{kk'}D_{00}$, where $\bar{D}_{kk'}$ denotes the Hermitian part $\frac{1}{2}(D_{kk'}+D^*_{k'k})$ as in Eq.~\eqref{eq:harmworking}, so that the term $-\hbar\frac{\Delta D}{2M}(\hat p^2-\frac{\hbar}{2})$ in Eq.~\eqref{eq:workingeq} becomes $-\frac{\hbar}{2M}\sum_{k,k'}\Delta D_{kk'}(\hat p_k\hat p_{k'}-\frac{\hbar}{2}\delta_{kk'})$, and the upper left element of $\mat A$ becomes a block with elements $\delta_{kk'}\Delta\varepsilon_k/\hbar-\hbar\Delta D_{kk'}/M$.
The off-diagonal elements $\Delta D_{kk'}$ arise whenever several quantum coordinates couple to the same classical motion, e.g., $\Delta D_{kk'}=-2d_{0k}d_{0k'}$ for harmonic oscillators that are displaced by the same $Q$, and NOVA is only exact for such a model if they are included.
The first-order couplings $d_{kk'}$ between different fundamentals are of higher order in $\hbar$ and thus only enter NOV(PT2) in Sec.~\ref{sec:novpt2}.

\subsection{NOV(PT2)}
\label{sec:novpt2}

In NOVA, $\varepsilon_0(Q)$ is truncated at harmonic order and the excitation energies and NACs are assumed to be constant in $Q$.
In NOV(PT2), we go beyond these approximations using second-order perturbation theory.
First, we define the zeroth-order states using the approximate Hamiltonian in Eq.~\eqref{eq:unperturbed}:
\begin{equation}
    \mathcal{\hat H}^{(0)}\vert n_1,n_2\rangle=E^{\text{NOVA}}_{n_1n_2}\vert n_1,n_2\rangle
\end{equation}
where $E^{\text{NOVA}}_{n_1n_2} = \sum_\rho \hbar\omega_\rho (n_\rho+\half)$.
Next, we add higher-order corrections to describe anharmonicity.
Following conventional VPT2 theory,\autocite{nielsen1951,aliev1985,barone2013,franke2021} the full Hamiltonian can be written in orders of a formal expansion parameter $\lambda$ as
\begin{equation}
    \mathcal{\hat H}_\lambda =\mathcal{\hat H}^{(0)}+\lambda\mathcal{\hat H}^{(1)}+\lambda^2\mathcal{\hat H}^{(2)}+\dots
    \label{eq:fullperturbedseries}
\end{equation}
For $\lambda\to1$, the Hamiltonian of Eq.~\eqref{eq:workingeq} is recovered up to constant terms.
In this perturbative theory, the quantities $\varepsilon_0$, $\Delta\varepsilon_k$, $d_{0k}$, $d_{kk'}$, $D_{00}$, and $\Delta D_{kk'}$ are expanded in a Taylor series in $Q$ around $Q_0$.
$\mathcal{\hat H}^{(1)}$ then contains the terms one order higher in the expansion of these quantities than $\mathcal{\hat H}^{(0)}$, and $\mathcal{\hat H}^{(2)}$ contains one more order than $\mathcal{\hat H}^{(1)}$. 
These orders are summarized in Table~\ref{tab:ptorders}, where we observe that each power of $\lambda$ corresponds to a factor of $\hbar^{1/2}$.
Accordingly, $\mathcal{\hat H}^{(n)}$ collects the terms of order $\hbar^{1+n/2}$, as demonstrated in the Appendix.
Here, the order refers to the formal leading order in $\hbar$,
meaning that some higher-order $\hbar$ terms will be carried along, which is the main advantage of NOV(PT2) over conventional VPT2\@.
Finally, using Rayleigh--Schrödinger perturbation theory to $\mathcal{O}(\lambda^2)$, the corrected energies for nondegenerate levels then read (for a two-dimensional system)
\begin{equation}
    E_{n_1n_2}^{\text{NOV(PT2)}}=
    E_{n_1n_2}^\text{NOVA} + \langle n_1,n_2\vert \mathcal{\hat H}^{(2)}\vert n_1,n_2\rangle
    + \sum_{(n_a,n_b)\neq(n_1,n_2)}\frac{\vert \langle n_1,n_2\vert \mathcal{\hat H}^{(1)}\vert n_a, n_b\rangle\vert^2}{E^{\text{NOVA}}_{n_1n_2}-E^{\text{NOVA}}_{n_an_b}}
\end{equation}
Again, this formula is easy to extend to multiple dimensions
although with some standard modifications to correctly account for degenerate levels.\autocite{mills1972,barone2005}

\begin{table}
\caption{Partitioning of $\mathcal{\hat H}$ of Eq.~\eqref{eq:fullperturbedseries} for higher-order treatment.
Each entry is the order of the series expansion in the classical coordinates. 
The assignment follows the orders in $\hbar$ derived in the Appendix.
Order 0 of $\varepsilon_0$ and $D_{00}$ only adds a constant, and order 1 of $\varepsilon_0$ vanishes at $Q_0$ by construction.
The last column gives the leading order in $\hbar$ of the coefficients.}
\label{tab:ptorders}
\centering
\begin{tabular}{ccccc}
\toprule
 & $\mathcal{\hat H}^{(0)}$ & $\mathcal{\hat H}^{(1)}$ & $\mathcal{\hat H}^{(2)}$ & order in $\hbar$ \\\midrule
$\varepsilon_0$ & 0,2 & 3 & 4 & $\hbar^{0}$ \\
$\Delta\varepsilon_k$ & 0 & 1 & 2 & $\hbar$ \\
$d_{0k}$ & 0 & 1 & 2 & $\hbar^{-1/2}$ \\
$D_{00}$ & 0 & 1 & 2 & $\hbar^{-1}$ \\
$\Delta D_{kk'}$ & 0 & 1 & 2 & $\hbar^{-1}$ \\
$d_{kk'}$ & -- & 0 & 1 &  $\hbar^{0}$ \\
\bottomrule
\end{tabular}
\end{table}

In particular, for several quantum coordinates, the mapping is complemented by the NACs $d_{kk'}$ between different non-degenerate fundamentals, $\sum_{k\neq k'}\vert\psi_k\rangle d_{kk'}\langle\psi_{k'}\vert\mapsto\sum_{k<k'}d_{kk'}(\hat a_k^\dagger\hat a_{k'}-\hat a_{k'}^\dagger\hat a_k)$, which adds the term $\frac{1}{2M}\sum_{k<k'}(d_{kk'}\cdot\hat P+\hat P\cdot d_{kk'})(\hat q_k\hat p_{k'}-\hat q_{k'}\hat p_k)$ to Eq.~\eqref{eq:workingeq}.
These NACs vanish for displaced harmonic oscillators and require an anharmonic coupling, so that they are of order $\hbar^0$ and enter $\mathcal{\hat H}^{(1)}$ with their values at $Q_0$, whereas their first-order derivative enters $\mathcal{\hat H}^{(2)}$.
Away from $Q_0$, the excitation energies of a degenerate level form a real symmetric matrix $\Delta\varepsilon_{kk'}$, which is mapped via $\sum_{kk'}\Delta\varepsilon_{kk'}\hat a^\dagger_k\hat a_{k'}$, and whose derivatives enter like those of $\Delta\varepsilon_{k}$.

For real molecules, in which the quantum atom moves in three dimensions, the rotations of the classical nuclei additionally couple the angular momenta of the quantum and classical subsystems.
Owing to their orders in $\hbar$, the resulting additional terms do not contribute to NOVA, but they become important for NOV(PT2).
Note, however, that some of the contributions of the rotations are already contained in the Cartesian second-order couplings $D_{00}$ and $\Delta D_{kk'}$, which are thus already included in NOVA\@.
The additional explicit terms required for NOV(PT2) are given in Sec.~\ref{sec:rotation}.

\subsection{Relation to NEO(V)}

The NEO(V) method has been proposed for obtaining vibrational frequencies within the NEO framework.\autocite{yang2019,culpitt2019}
The squared frequencies are the eigenvalues of the mass-weighted extended Hessian $\mat M^{-1/2}\mat H_\text{ext} \mat M^{-1/2}$, where $\mat M=\text{diag}(M_1,\dots,m_1,\dots)$ is the matrix of the masses of all coordinates in $Q$- and $q$-space, and
\begin{equation}
    \mat H_\text{ext}=\begin{pmatrix} \mat H_{QQ} & \mat H_{qQ}^{T} \\ \mat H_{qQ} & \mat H_{qq} \end{pmatrix}
\end{equation}
with the blocks
\begin{subequations}
\begin{eqnarray}
    \mat H_{QQ}&=&\mat K_{00}+\mat R^T\mat H_{qq} \mat R\\ 
    \mat H_{qQ}&=&-\mat H_{qq}\mat R\\
    \mat H_{qq}&=&\frac{m}{\hbar^2}\mat U\,\text{diag}(\Delta\varepsilon_k^2)\,\mat U^T\\
    \mat R &=& \frac{\partial\langle\psi_0\vert\hat q\vert\psi_0\rangle}{\partial Q}
\end{eqnarray}
\end{subequations}
These equations rely on the fundamental excitation energies of the quantum subsystem, $\Delta\varepsilon_k(Q_0)$ and the Hessian $\mat K_{00}$ of the ground-state energy $\varepsilon_0(Q)$.
The Jacobian $\mat R$ describes the change of the position expectation value of the ground state when varying the coordinates in $Q$-space.
The concept behind this construction is that the Schur complement should recover the adiabatic Hessian $\mat H_{QQ}-\mat H_{qQ}^T\mat H_{qq}^{-1}\mat H_{qQ}=\mat K_{00}$.

These expressions follow from Ref.~\cite{yang2019} when the NEO-DFT and NEO-TDDFT quantities are replaced with the exact results from Eq.~\eqref{eq:quantumproblem}.
Differences between NEO(V), NOVA, and NOV(PT2) reported below therefore reflect methodological differences, not the PES or the underlying $q$-space eigenstates.
An important difference is that NEO(V) requires the choice of an orthogonal matrix $\mat U$, which assigns excitation energies $\Delta\varepsilon_k$ to directions in $q$-space. 
Following the suggestion of Ref.~\cite{yang2019}, $\mat U$ is defined as the matrix of eigenvectors which diagonalizes the Hessian of the Born--Oppenheimer PES $V(q,Q_0)$ with respect to the coordinates of the quantum atom at its potential minimum and with the classical nuclei fixed.
The excited states are then assigned one-to-one to the eigenvectors by maximizing the total overlap with their transition moments $\langle\psi_0\vert\hat{q}\vert\psi_k\rangle$.

It turns out that NEO(V) is the special case of NOVA for a displaced harmonic quantum subsystem.
To see this, we complete the square in the NEO(V) potential:
\begin{equation}
    \frac{1}{2}\begin{pmatrix}Q & q\end{pmatrix}\mat H_\text{ext} \begin{pmatrix} Q \\ q\end{pmatrix}=\frac{m\Delta\varepsilon^2}{2\hbar^2}(q-RQ)^2+\frac{1}{2}K_{00}Q^2
\end{equation}
where now $Q$ and $q$ denote displacements from $Q_0$ and from $\langle\psi_0\vert\hat q\vert\psi_0\rangle|_{Q_0}$, respectively, and
for a single coordinate in each space, $\mat R$ and $\mat K_{00}$ reduce to the scalars $R$ and $K_{00}$.
This describes a harmonic oscillator of frequency $\Delta\varepsilon/\hbar$ centered at $RQ$.
The canonical transformation $q'=q-RQ$, $P'=P+Rp$ removes the coupling from the potential and moves it to the kinetic energy.
With $\tilde q=q'\sqrt{m\Delta\varepsilon/\hbar}$ and $\tilde p=p\sqrt{\hbar/(m\Delta\varepsilon)}$, the NEO(V) Hamiltonian becomes
\begin{equation}
    \mathcal{\hat H}_\text{NEO(V)}=\frac{\hat P'^2}{2M}-\frac{R\sqrt{m\Delta\varepsilon/\hbar}}{M}\hat P'\hat {\tilde p}+\frac{1}{2}\left(\frac{\Delta\varepsilon}{\hbar}+\frac{R^2m\Delta\varepsilon}{\hbar M}\right)\hat {\tilde p}^2+\frac{1}{2}K_{00}\hat Q^2+\frac{1}{2}\frac{\Delta\varepsilon}{\hbar}\hat {\tilde q}^2
\end{equation}
This has exactly the same form as the zeroth-order NOVA Hamiltonian, i.e., Eq.~\eqref{eq:workingeq} with $\varepsilon_0$ expanded to second order, $\Delta\varepsilon$ and the couplings taken at $Q_0$, and constant terms dropped.
Comparing the coefficients gives the replacements
\begin{equation}
    d_{01}\rightarrow -\frac{R}{\hbar}\sqrt{\frac{m\Delta\varepsilon}{2}},\quad \Delta D \rightarrow -2d_{01}^2\label{eq:neoreplacement}
\end{equation}
This can be compared to the values in Table~\ref{tab:harmonicconstants} with $\kappa=R$.
It follows from this equivalence that NEO(V) is exact for the coupled quadratic potential of Eq.~\eqref{eq:tullyproblem}.
However, in the case of anharmonic potentials, NOVA uses the actual coupling elements $d_{01}$ and $\Delta D$ instead of inferring them from $\mat R$.
Therefore, the main difference between these two methods is their treatment of the anharmonic response of the quantum subsystem to the classical coordinates.
Additionally, NOVA works directly with adiabatic eigenstates and therefore only requires identifying the fundamental states, but does not require the arbitrary choice of $\mat U$.
Most importantly, NOVA allows for an extension to NOV(PT2) to treat anharmonicity in the $Q$-space,
for which NEO(V) has no equivalent.

\subsection{Application to a Morse Oscillator}

To test our method on a more demanding case, we consider a system including a Morse oscillator,
defined by Eq.~\eqref{eq:hamiltonian} with
\begin{align}
    \hat{H}_0(Q) = \frac{\hat{p}^2}{2m} + \half k_{QQ} Q^2 + V_\text{Morse}(q-Q)
\end{align}
where $V_\text{Morse}(q-Q) = D_\mathrm{e}[1 - \eu{-a(q-Q)}]^2$, with $k_{QQ} = 16\,000\,\mathrm{kJ}\,\mathrm{mol}^{-1}\,\text{\AA}^{-2}$,
$D_\mathrm{e} = hc\,\omega_\mathrm{e}/(4\chi_\mathrm{e})$,
$a = \sqrt{8\pi^2cm\omega_\mathrm{e}\chi_\mathrm{e}/h}$,
$\omega_\mathrm{e} = 2000\,\mathrm{cm}^{-1}$ and masses as in the harmonic case. 
The dimensionless anharmonicity parameter $\chi_\mathrm{e}$ is varied.
Note that this Hamiltonian is anharmonic in both $q$ and $Q$ and is not separable in $q$ and $Q$.

Since the potential depends on $q$ only through $q-Q$, we have $\psi_j(q;Q)=\psi_j(q-Q)$.
The couplings $d_{ij}=\langle\psi_i\vert\partial_Q\psi_j\rangle$ and $D_{ij}=\langle\psi_i\vert\partial_Q^2\psi_j\rangle$ are therefore independent of $Q$.
Although in principle the energies, wavefunctions and couplings are known analytically for a Morse oscillator, in practice, it is simple to evaluate them numerically with a sine discrete variable representation~(DVR)\autocite{colbert1992} in $q$, and likewise the exact reference frequencies with a two-dimensional sine-DVR in $(q,Q)$.
The NOVA frequencies were then obtained by diagonalizing the matrix $\mat{K}$ of Eq.~\eqref{eq:unperturbed}.

\begin{figure}
    \centering
    \includegraphics[width=0.5\linewidth]{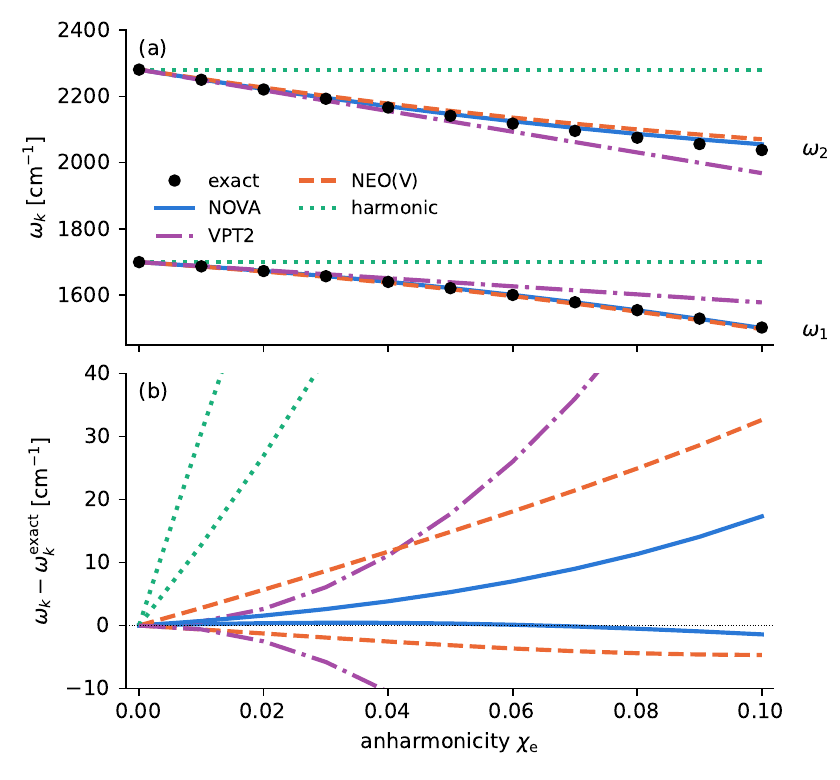}
    \caption{Calculated frequencies for the Morse-oscillator system.
    Exact quantum results are shown with black dots, the NOVA method with solid lines, NEO(V) with dashed lines, conventional VPT2 with dash-dotted lines, and the harmonic approximation with dotted lines.
    Panel a): frequencies as a function of the anharmonicity parameter $\chi_\mathrm{e}$.
    Panel b): deviation from the exact results.
    For NOVA and NEO(V), the upper curve in panel b) belongs to $\omega_2$ and the lower one to $\omega_1$, and vice versa for VPT2.
    For the harmonic approximation, the steeper curve belongs to $\omega_2$.
    The deviations of the harmonic approximation and of VPT2 at larger $\chi_\mathrm{e}$ exceed the plotted range.
    }
    \label{fig:morse}
\end{figure}

The resulting frequencies are shown in Figure~\ref{fig:morse}, together with the numerically exact reference.
The plot also shows NEO(V), conventional VPT2, and the harmonic approximation from the two-dimensional Hessian at the potential minimum.
Both NEO(V) and NOVA significantly improve upon the simple harmonic treatment.
This is because they use $\Delta\varepsilon$ to define the effective harmonic frequency of the quantum subsystem instead of relying on a harmonic approximation at the potential minimum.
However, the errors of NOVA are about half as large as those of NEO(V) or smaller, due to the more rigorous treatment of nonadiabatic coupling between the quantum and classical subsystems.
Because $\Delta\varepsilon$ and all couplings are independent of $Q$ and $\varepsilon_0(Q)$ is harmonic, all higher-order terms vanish and NOV(PT2) coincides with NOVA for this system.
The remaining error therefore stems from the mapping itself, which assumes equidistant levels and the coupling recursions of a harmonic ladder, although it remains below 1\% even for the very strong anharmonicity of $\chi_\mathrm{e}=0.1$.
In fact, it significantly outperforms VPT2 in this regime, despite the fact that the latter is known to be exact for a one-dimensional Morse oscillator.

\section{Application to Molecules}
\label{sec:application}
The theory presented in Section~\ref{sec:theory} %
can be applied to calculate the vibrational frequencies of polyatomic molecules.
As is often the case in quantum mechanics, complications arise in the treatment of rotational degrees of freedom.  
This introduces additional terms that do not contribute to the leading-order NOVA method and only appear in the higher-order NOV(PT2) method.
We therefore leave the discussion to Sec.~\ref{sec:rotation} after we have introduced the basic concept.
In the following, we treat exactly one hydrogen atom in $q$-space, with coordinates $q_x,q_y,q_z$, and everything else in $Q$-space, with the set of coordinates $\{Q\}$.

\subsection{Cartesian Coordinates}
In Cartesian coordinates, the full Hamiltonian of the system reads
\begin{subequations}
\begin{eqnarray}
    \hat H = \sum_{A\in Q\text{-space}}\frac{\hat P^2_{A}}{2M_{A}}+\hat H_0(\{Q\})
\end{eqnarray}
with
\begin{eqnarray}
    \hat H_0(\{Q\})=\sum_{a\in \{x,y,z\}}\frac{\hat p_{a}^2}{2m}+V(q_x,q_y,q_z,\{Q\})
\end{eqnarray}
\end{subequations}
Here, $M_A$ are the masses of the classical nuclei, $m$ is the mass of the hydrogen atom, and $V$ is the Born--Oppenheimer PES of the molecule.

The corresponding Schr\"odinger equation for $\hat H_0$ can be solved numerically by discretizing the $q$-space, employing a particle-in-a-box DVR,\autocite{colbert1992} and solving the resulting matrix eigenvalue problem for the lowest states with the implicitly restarted Lanczos method of ARPACK,\autocite{lehoucq1998} which only requires matrix--vector products.
The same PESs are used for each method, namely those of Refs.~\cite{vanmourik2001} for \ce{HCN}, \cite{cornaton2016} for \ce{FHF-}, \cite{egorov2026} for \ce{CHF3}, \cite{huang2019} for \ce{(HF)_2}, and \cite{wang2014} for \ce{CHD3}.
The eigenfunctions obtained this way are then used to calculate first-order NACs $d_{ij}$ via the Hellmann--Feynman theorem, and second-order NACs $D_{ij}$ by iteratively solving the coupled-perturbed response equations\autocite{lengsfield1992}.
The numerical details for these calculations are given in the Supporting Information.

We illustrate the process of obtaining the NOVA and NOV(PT2) frequencies for the example of \ce{HCN}\@.
First, the minium-energy geometry, $Q_0$, is optimized with respect to the energy of the ground-state $\varepsilon_0(Q)$.
In the HCN molecule, the eigenvalues of the quantum subproblem depend only on the C--N distance $R$, since they are invariant to translation and rotation of the two classical nuclei.
We find a minimum-energy bond length of $R_0=2.1801\,\text{bohr}$, which due to the zero-point energy effects of the H atom is slightly longer than the bond length $R_\mathrm{e}=2.1785\,\text{bohr}$ of the equilibrium geometry on the PES\@.

\begin{figure}
    \centering
    \includegraphics[width=\linewidth]{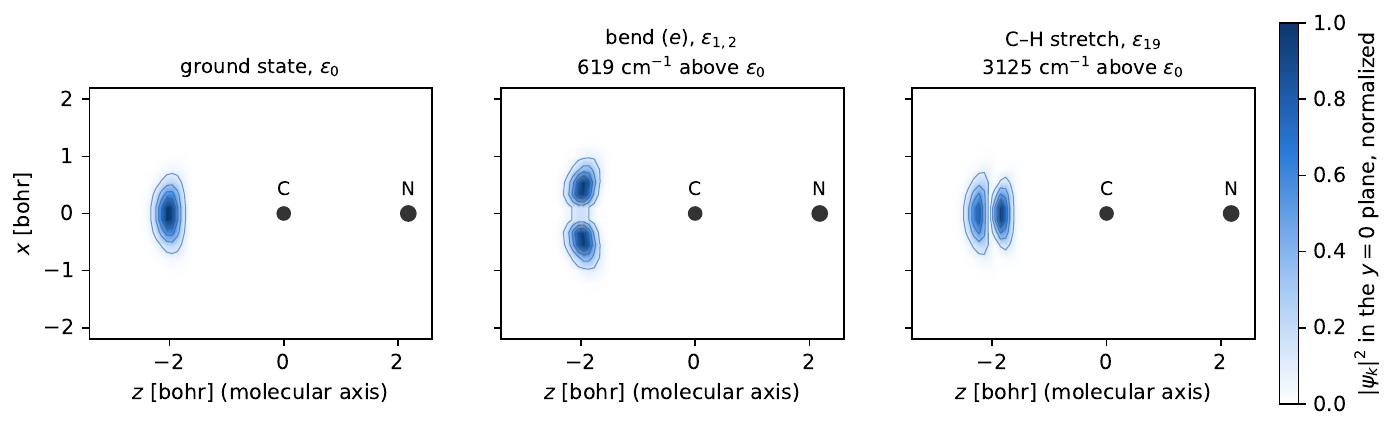}
    \caption{Probability densities of the wavefunction of the H atom in HCN at a fixed C--N distance of $R_0=2.180\,\text{bohr}$. 
    The vibrational modes are assigned by counting nodal surfaces in specific directions.}
    \label{fig:hcn_psi2}
\end{figure}

At this value of $Q_0$, the excited vibrational states of the atom in $q$-space are then assigned.
This can be done either by comparing excitation energies with reference values or by interpreting the corresponding wavefunctions.
Cuts through the wavefunctions corresponding to the ground state~($k=0$), the bending mode~($k=1$), and the C--H stretching mode~($k=19$) are shown in Figure~\ref{fig:hcn_psi2}.
Note that the bending mode is doubly degenerate and hence carries the symmetry label $(e)$, and both of its states are mapped onto separate bosonic ladders with the same frequencies.
The fundamental excitation of the bend is $619\,\mathrm{cm}^{-1}$ and that of the stretch is $3125\,\mathrm{cm}^{-1}$, which on their own would be very poor approximations to the true frequencies of HCN (718.9 and 3307.7$\,\mathrm{cm}^{-1}$). %

Next, using the vibrational states at $Q_0$, the nonadiabatic coupling elements $d_{ij}$, $D_{ij}$, and the series expansion of $\varepsilon_k$ to second order are obtained analytically. 
This information is inserted into the matrices $\mat{A}$ and $\mat{B}$
and solved for the NOVA frequencies (721.4 and $3313.0\,\mathrm{cm}^{-1}$), which, due to the coupling between the quantum subsystem and the classical atoms, are much closer to exact results.
In addition, one obtains a frequency for the C--N stretch, which is coupled to the H atom by the NOVA framework.

\begin{figure}
    \centering
    \includegraphics[width=0.6\linewidth]{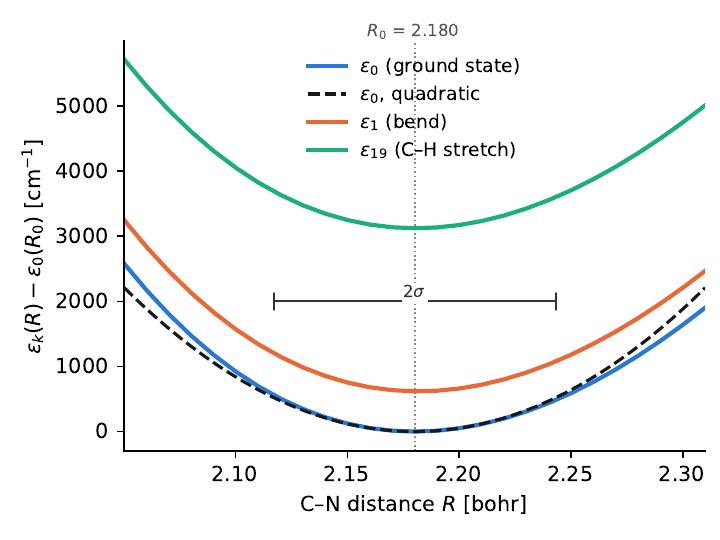}
    \caption{Energies $\varepsilon_k$ of the quantum H atom in HCN, relative to $\varepsilon_0(R_0)$, as a function of the C--N distance $R$, for the ground state ($k=0$), the bend ($k=1$), and the C--H stretch ($k=19$).
    The dashed line is the quadratic approximation to $\varepsilon_0$ around its minimum $R_0$.
    The dotted line marks $R_0=2.180$~bohr, and the bar indicates a range of $\pm\sigma$, where $\sigma$ is the standard width of a harmonic oscillator with the harmonic frequency at the minimum of $\varepsilon_0$.}
    \label{fig:hcn_r_vs_e}
\end{figure}

\begin{figure}
    \centering
    \includegraphics[width=\linewidth]{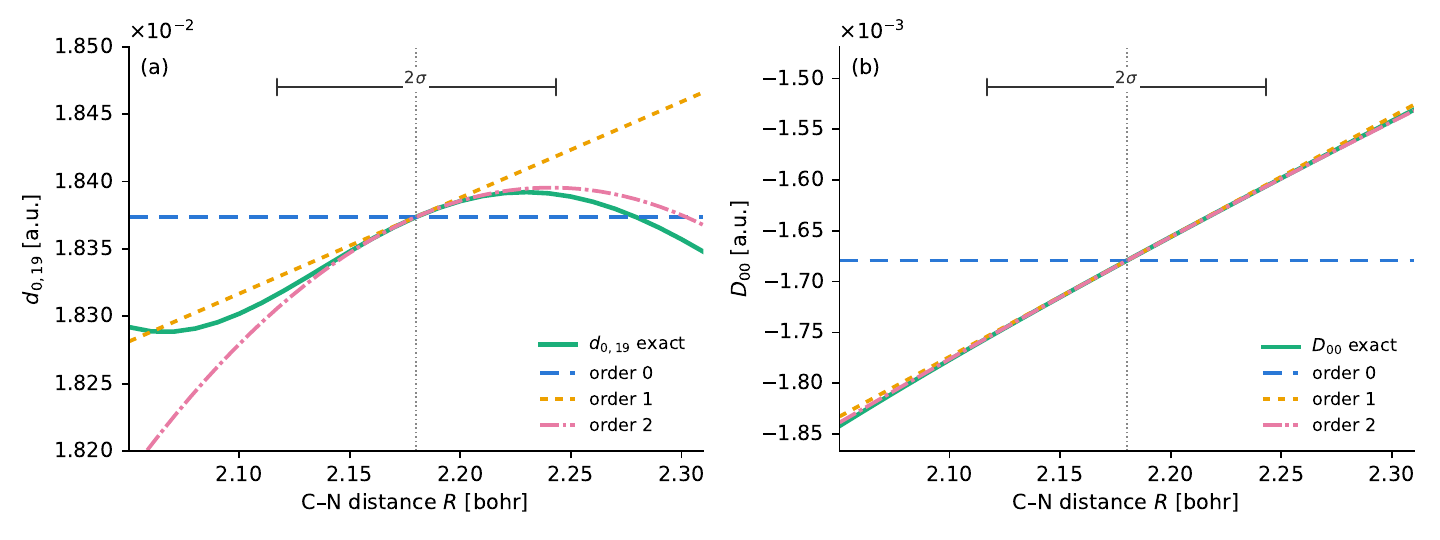}
    \caption{Panel a): first-order nonadiabatic coupling $d_{0,19}$ in HCN as a function of the C--N distance $R$, together with its Taylor expansions to zeroth, first, and second order about $R_0$.
    Panel b): diagonal second-order correction factor $D_{00}$ together with the same expansions.
    The dotted line and horizontal bar are as in Figure~\ref{fig:hcn_r_vs_e}.}
    \label{fig:hcn_r_vs_d}
\end{figure}

For NOV(PT2), further information of the dependence of these quantities on the classical coordinates is additionally required.
The derivatives of the couplings and the higher derivatives of $\varepsilon_0$ required for NOV(PT2) are obtained employing a numerical differentiation scheme around the minimum.%
\footnote{Note that, as in conventional VPT2, one only requires semidiagonal elements of the fourth-derivative tensor for non-degenerate modes, which could be exploited to avoid the prohibitive fourth-order scaling in larger molecules.}
The energy levels $\varepsilon_k(R)$ and the nonadiabatic couplings as a function of the C--N distance are shown in Figures~\ref{fig:hcn_r_vs_e} and~\ref{fig:hcn_r_vs_d}.
In these figures, $\sigma=\sqrt{\hbar/(2\mu\Omega)}$ denotes the standard width of a harmonic oscillator eigenfunction with the reduced mass $\mu=M_\mathrm{N}M_\mathrm{C}/(M_\mathrm{N}+M_\mathrm{C})$ and frequency $\Omega=\sqrt{K_{00}/\mu}$ obtained at the minimum of $\varepsilon_0$.
This width indicates the range of $R$ that is required for modeling the fundamental vibrations. %
In particular, the vibrational wavefunctions of the ground and fundamental states are localized within a few $\sigma$ around the minimum, so the Taylor expansions of $\varepsilon_k$, $d_{ij}$, and $D_{ij}$ underlying NOV(PT2) only need to be accurate over this range. %
In particular, within $\pm\sigma$, the quadratic approximation of $\varepsilon_0$ is reasonable, with deviations of less than 50~cm$^{-1}$ (dashed line in Figure~\ref{fig:hcn_r_vs_e}). %
Further away from the minimum, the deviations %
grow quickly to more than 300~cm$^{-1}$ at a distance of $2\sigma$, where the fundamental still has considerable amplitude.
This error is corrected by expanding the series to fourth order, leaving an approximation that is indistinguishable by eye on this scale.
This illustrates the importance of the cubic and quartic terms included in NOV(PT2).

In the same way, the values of the nonadiabatic coupling elements as a function of the C--N bond length are shown in Figure~\ref{fig:hcn_r_vs_d}.
Note that $d_{0,19}$ varies by about 0.6\% and $D_{00}$ by about 20\% over the plotted range, relative to their values at $R_0$.
Similarly to the energies, Taylor expansions (in this case only up to second order) are significantly more accurate representations than the zeroth-order approximation included in NOVA\@.
With these expansions, NOV(PT2) recovers the exact frequencies to within one or two wavenumbers.

\subsection{Rotational Coupling in Cartesian Coordinates}
\label{sec:rotation}

The additional explicit terms derived in this section do not contribute to NOVA and are only required for NOV(PT2).
They stem from the rotational part of the kinetic energy of the classical nuclei in Cartesian coordinates and complement its internal part treated in Sec.~\ref{sec:novpt2}.
This rotation can be described by the angular momentum around the center of mass (COM) of the classical subsystem.
The NAC along a rotational mode of the classical nuclei about their principal axes $\mathbf{e}_\alpha$ is (due to conservation of angular momentum) given by the matrix elements of the angular momentum of the quantum atom, $\hat\ell^\alpha=\mathbf{e}_\alpha\cdot((\mathbf{\hat{q}}-\mathbf{R}_\mathrm{COM})\times\mathbf{\hat p})$, such that\autocite{littlejohn2023,athavale2023}
\begin{equation}
    \ell^\alpha_{ij}=\sum_{A} \mathbf{d}^A_{ij}\cdot\big(\mathbf{e}_\alpha\times(\mathbf{R}_A-\mathbf{R}_\mathrm{COM})\big)=-\frac{\iu}{\hbar}\langle\psi_i\vert\hat\ell^\alpha\vert\psi_j\rangle
    \label{eq:ellrot}
\end{equation}
where $\mathbf d^A_{ij}=\langle\psi_i\vert\nabla_{\mathbf{R}_A}\vert\psi_j\rangle$ is the three-dimensional NAC vector corresponding to the classical nucleus $A$.
In practice, the values of of $\ell^\alpha_{ij}$ are directly obtained from the quantum angular momentum operator.
The angular momentum is expanded in $Q$ and~(similarly to the NACs) is mapped onto the bosonic ladders: $\hat L_\alpha=\hat L_{\alpha,\text{f}}+\hat L_{\alpha,\text{c}}$, with
\begin{equation}
    \hat L_{\alpha,\text{f}}=-\sqrt{2\hbar}\sum_k\ell^\alpha_{0k}\,\hat p_k,\qquad
    \hat L_{\alpha,\text{c}}=-\sum_{k<k'}\ell^\alpha_{kk'}\big(\hat q_k\hat p_{k'}-\hat q_{k'}\hat p_k\big)
    \label{eq:Lmap}
\end{equation}
Here, $\hat L_{\alpha,\text{f}}$ couples the ground state to the fundamentals and stems from the displacement of the quantum atom from $\mathbf{R}_\mathrm{COM}$, whereas $\hat L_{\alpha,\text{c}}$ couples the fundamentals among each other and is the angular momentum of the quantum atom about its reference position, e.g., $\ell^z_{kk'}=\pm1$ for a degenerate bend.

As in conventional VPT2,\autocite{nielsen1951,mills1972} the rotations of the classical nuclei are separated by the Eckart conditions,\autocite{eckart1935,watson1968} and in Watson's Hamiltonian, the rotational part of the kinetic energy of the classical nuclei is $\frac{1}{2}\sum_{\alpha\beta}(\hat J_\alpha-\hat\pi_\alpha)\mu_{\alpha\beta}(\hat J_\beta-\hat\pi_\beta)$, where $\hat J_\alpha$ generates the rotations of their frame and $\mu_{\alpha\beta}(\tilde Q)$ is the effective inverse inertia tensor, with $\mu_{\alpha\beta}(Q_0)=\mu_\alpha\delta_{\alpha\beta}$ given by the inverse principal moments of inertia $\mu_\alpha$, and where the vibrational angular momenta $\hat\pi_\alpha=\sum_{uv}\zeta^\alpha_{uv}\tilde Q_u\tilde P_v$ are those of the classical nuclei.
Here, $\tilde Q_u$ and $\tilde P_u$ are the internal normal coordinates and momenta of the classical nuclei, and $\zeta^\alpha_{uv}=\sum_A(\mathbf{l}_{A,u}\times \mathbf{l}_{A,v})\cdot \mathbf{e}_\alpha$ are the Coriolis coupling constants,\autocite{mills1972} where $\mathbf{l}_{A,u}$ is the mass-weighted displacement of nucleus $A$ in mode $u$.
The NACs along the internal modes are $d_{ij}^v=\sum_A \mathbf{l}_{A,v}\cdot\mathbf d^A_{ij}/\sqrt{M_A}$, and $\hat{d}^v$ denotes the matrix of all $d_{ij}^v$.
Note that $\mu_\alpha$ and $\zeta^\alpha_{uv}$ are defined only in terms of the classical nuclei, since the quantum atom enters through the NACs.
In the adiabatic basis, $\hat J_\alpha$ and $\tilde P_v$ also act on the adiabatic states, via the usual substitution $\tilde P_v\to\tilde P_v-\iu\hbar \hat{d}^v$.\autocite{littlejohn2023,matyus2019}
Hence, both the rotation of the frame generated by $\hat J_\alpha$ and the internal circulation generated by $\hat\pi_\alpha$ drag the adiabatic states along, which adds the NACs $\hat{\ell}^\alpha$ and $\sum_{uv}\zeta^\alpha_{uv}\tilde Q_u \hat{d}^v$ along these motions, respectively.
Within the mapping of Eqs.~(5), complemented by that of the NACs $d_{kk'}$ between different fundamentals in Sec.~\ref{sec:novpt2}, the rotational kinetic energy for total angular momentum $J=0$ becomes $\frac{1}{2}\sum_{\alpha\beta}(\hat\pi_\alpha+\hat\pi_{\alpha,\text{f}}+\hat\pi_{\alpha,\text{c}}+\hat L_\alpha)\mu_{\alpha\beta}(\hat\pi_\beta+\hat\pi_{\beta,\text{f}}+\hat\pi_{\beta,\text{c}}+\hat L_\beta)$, with $\hat L_\alpha$ from Eq.~\eqref{eq:Lmap} and
\begin{equation}
    \hat\pi_{\alpha,\text{f}}=\sqrt{2\hbar}\sum_{uvk}\zeta^\alpha_{uv}\tilde Q_u\,d_{0k}^v\,\hat p_k,\qquad
    \hat\pi_{\alpha,\text{c}}=\sum_{uv}\zeta^\alpha_{uv}\tilde Q_u\sum_{k<k'}d_{kk'}^v\big(\hat q_k\hat p_{k'}-\hat q_{k'}\hat p_k\big)
    \label{eq:pimap}
\end{equation}
which are the analogs of $\hat L_{\alpha,\text{f}}$ and $\hat L_{\alpha,\text{c}}$ for the internal rotation.
Thus, $\hat L_{\alpha,\text{f}}$ and $\hat\pi_{\alpha,\text{f}}$ account for the leading contributions of the quantum atom to the inertia and to the Coriolis coupling, which are not contained in $\mu_\alpha$ and $\zeta^\alpha_{uv}$ of the classical nuclei alone.\autocite{bunker1977,bunker1980}
This has the form of the Watson Hamiltonian\autocite{watson1968} with $\hat\pi_\alpha$ replaced by $\hat\pi_\alpha+\hat\pi_{\alpha,\text{f}}+\hat\pi_{\alpha,\text{c}}+\hat L_\alpha$, in analogy to molecules with electronic angular momentum.\autocite{bunker2006,brown2003}
For general $J$, $\hat\pi_\alpha+\hat\pi_{\alpha,\text{f}}+\hat\pi_{\alpha,\text{c}}+\hat L_\alpha$ is replaced by $\hat\pi_\alpha+\hat\pi_{\alpha,\text{f}}+\hat\pi_{\alpha,\text{c}}+\hat L_\alpha-\hat J_\alpha$.
The part $\frac{1}{2}\sum_{\alpha\beta}(\hat L_{\alpha,\text{f}}+\hat\pi_{\alpha,\text{f}})\mu_{\alpha\beta}(\hat L_{\beta,\text{f}}+\hat\pi_{\beta,\text{f}})$ is already contained in the Cartesian second-order couplings $D_{00}$ and $\Delta D_{kk'}$ of Sec.~\ref{sec:novamd}, as are the products of $\hat L_{\alpha,\text{c}}+\hat\pi_{\alpha,\text{c}}$ with itself between non-degenerate states.
However, the products of $\hat L_{\alpha,\text{f}}+\hat\pi_{\alpha,\text{f}}$ with $\hat L_{\beta,\text{c}}+\hat\pi_{\beta,\text{c}}$ belong to $D_{0k}$, which the mapping omits, and the products of $\hat L_{\alpha,\text{c}}$ between degenerate states are missing in $D$, since the degenerate partners are excluded from the response equations.
Products of $\hat L_{\alpha,\text{c}}$ in which only one factor couples degenerate states are neglected.
Hence, within the present approximation, the only terms we have to add to the Hamiltonian are
\begin{subequations}
\begin{eqnarray}
    \mathcal{\hat H}_\text{rovib}&=&\frac{1}{2}\sum_{\alpha\beta}\Big[\hat\pi_\alpha\mu_{\alpha\beta}\hat\pi_\beta+\big\{\hat\pi_\alpha,\mu_{\alpha\beta}\big(\hat\pi_{\beta,\text{f}}+\hat\pi_{\beta,\text{c}}+\hat L_{\beta,\text{f}}+\hat L_{\beta,\text{c}}\big)\big\}\Big]-\frac{\hbar^2}{8}\sum_\alpha\mu_{\alpha\alpha}\label{eq:Hrovib}\\
    \mathcal{\hat H}_D&=&\frac{1}{2}\sum_{\alpha\beta}\mu_{\alpha\beta}\Big[\big\{\hat L_{\alpha,\text{f}}+\hat\pi_{\alpha,\text{f}},\hat L_{\beta,\text{c}}+\hat\pi_{\beta,\text{c}}\big\}+\big(\hat L_{\alpha,\text{c}}\hat L_{\beta,\text{c}}\big)_\text{deg}\Big]\label{eq:HD}
\end{eqnarray}
\end{subequations}
where ``deg'' restricts both $\hat L_{\alpha,\text{c}}$ and $\hat L_{\beta,\text{c}}$ to pairs of degenerate states and $\{\cdot,\cdot\}$ is the anticommutator.
We Taylor expand $\hat L_{\alpha,\text{f}}=\hat L^{(0)}_{\alpha,\text{f}}+\hat L^{(1)}_{\alpha,\text{f}}$ and likewise for $\hat L_{\alpha,\text{c}}$, where the first term contains $\ell_{ij}^\alpha$ at $Q_0$ and the second is its first-order term in $\hat Q-Q_0$, and likewise $\mu_{\alpha\beta}(\hat Q)=\mu_\alpha\delta_{\alpha\beta}+\mu^{(1)}_{\alpha\beta}$ for the inverse inertia tensor, whose first-order term is in general not diagonal.
Collecting the terms according to their orders in $\hbar$ (see Appendix) yields the contributions
\begin{subequations}
\begin{eqnarray}
    \mathcal{\hat H}^{(1)}_\text{rot}&=&\sum_\alpha\mu_\alpha\Big[\hat\pi_\alpha\hat L_{\alpha,\text{f}}^{(0)}+\frac{1}{2}\big\{\hat L_{\alpha,\text{f}}^{(0)},\hat L_{\alpha,\text{c}}^{(0)}\big\}\Big]\label{eq:H1rot}\\
    \mathcal{\hat H}^{(2)}_\text{rot}&=&\sum_\alpha\mu_\alpha\Big[\frac{1}{2}\hat\pi_\alpha^2+\frac{1}{2}\big\{\hat\pi_\alpha,\hat L_{\alpha,\text{f}}^{(1)}\big\}+\hat\pi_\alpha\hat L_{\alpha,\text{c}}^{(0)}+\frac{1}{2}\big\{\hat L_{\alpha,\text{f}}^{(1)},\hat L_{\alpha,\text{c}}^{(0)}\big\}+\frac{1}{2}\big\{\hat L_{\alpha,\text{f}}^{(0)},\hat L_{\alpha,\text{c}}^{(1)}\big\}+\frac{1}{2}\big(\hat L_{\alpha,\text{c}}^{(0)}\big)^2_\text{deg}\Big]\nonumber\\
    &&{}+\sum_{\alpha\beta}\Big[\frac{1}{2}\big\{\hat\pi_\alpha,\mu^{(1)}_{\alpha\beta}\hat L_{\beta,\text{f}}^{(0)}\big\}+\frac{1}{2}\mu^{(1)}_{\alpha\beta}\big\{\hat L_{\alpha,\text{f}}^{(0)},\hat L_{\beta,\text{c}}^{(0)}\big\}\Big]\nonumber\\
    &&{}+\sum_\alpha\mu_\alpha\Big[\frac{1}{2}\big\{\hat\pi_\alpha,\hat\pi_{\alpha,\text{f}}\big\}+\frac{1}{2}\big\{\hat\pi_{\alpha,\text{f}},\hat L_{\alpha,\text{c}}^{(0)}\big\}+\frac{1}{2}\big\{\hat L_{\alpha,\text{f}}^{(0)},\hat\pi_{\alpha,\text{c}}\big\}\Big]\label{eq:H2rot}
\end{eqnarray}
\end{subequations}
to $\mathcal{\hat H}^{(1)}$ and $\mathcal{\hat H}^{(2)}$, respectively, while $\hat\pi_\alpha\hat L_{\alpha,\text{c}}^{(1)}$ is of higher order and the constant $-\frac{\hbar^2}{8}\sum_\alpha\mu_\alpha$ is dropped as it does not affect the excitation frequencies.
Since $\hat\pi_{\alpha,\text{f}}$ is of order $\hbar$, like $\hat\pi_\alpha$ and $\hat L_{\alpha,\text{c}}$, and $\hat\pi_{\alpha,\text{c}}$, with $d_{kk'}$ at $Q_0$, is of order $\hbar^{3/2}$, their explicit terms enter $\mathcal{\hat H}^{(2)}$ only in the last line of Eq.~\eqref{eq:H2rot}, whereas all other products with $\hat\pi_{\alpha,\text{c}}$ are of higher order.
Note that $\hat\pi_\alpha$, $\hat\pi_{\alpha,\text{f}}$, and $\hat\pi_{\alpha,\text{c}}$, and thus all terms containing them, vanish for a single internal classical coordinate, as in \ce{HCN} and \ce{FHF-}.

\subsection{Curvilinear Coordinates}
\label{sec:curvilinear}

In some cases, it can be desirable to use specialized coordinate systems to minimize correlation between different nuclear degrees of freedom.
Suitable curvilinear coordinates follow the natural motion of the nuclei, which can reduce both the couplings and the anharmonicity, and allow translations and rotations to be separated exactly, so that fewer classical coordinates remain (one instead of six for \ce{HCN}).
On the other hand, unlike the simple Cartesian case, the kinetic-energy operator has coefficients that generally depend on the classical coordinates $Q$, which adds further terms to the perturbative expansion that must be explicitly derived for each coordinate system.  Additional complexities arise if the coordinates can become singular, e.g., at linear geometries.
Nonetheless, such coordinate systems can in principle be incorporated into the NOVA and NOV(PT2) frameworks, since they do not depend on the choice of the quantum coordinates.

To demonstrate this, we once again investigate the \ce{HCN} molecule, this time in Jacobi instead of Cartesian coordinates.
The resulting Hamiltonian for vanishing total angular momentum reads
\begin{subequations}
\begin{eqnarray}
    \hat H = \frac{\hat P_R^2}{2\mu_R}+\hat H_0(R)
\end{eqnarray}
with
\begin{eqnarray}
    \hat H_0(R)=\frac{\hat p_r^2}{2\mu_r}+\frac{\hat l^2}{2\mu_RR^2}+\frac{\hat l^2}{2\mu_rr^2}+V(r,\theta,R)
\end{eqnarray}
\end{subequations}
where $R$ defines the C--N bond length and is the only coordinate in the $Q$-space.
The operator $\hat l$ denotes the angular momentum operator in $\theta,\varphi$, and $r, \theta,\varphi$ are the quantum coordinates in $q$-space.
Here, $r$ is the distance of the H atom from the center of mass of CN, $\theta$ the angle between the C--N axis and this distance vector, i.e.,\ the bending angle, and $\varphi$ the azimuthal angle of the H atom around the C--N axis.
The parameters $\mu_R$ and $\mu_r$ are the reduced masses of CN and of H relative to CN, respectively.
Since the rotation of the CN fragment is already contained in $\hat H_0$ through $\hat l^2/(2\mu_R R^2)$, the rotational terms of Sec.~\ref{sec:rotation} do not arise in these coordinates.

Comparing the two coordinate systems shows how the same physics is distributed differently between the quantum subsystem and the couplings.
In Cartesian coordinates, the H atom moves against the clamped C and N atoms, yielding a bending exictation of $\Delta \varepsilon=619\,\text{cm}^{-1}$. 
In Jacobi coordinates, the recoil and rotation of the CN fragment are already contained in $\hat H_0$ through $\mu_r$ and the $\hat l^2/(2\mu_R R^2)$ term, raising the bending excitation to $\Delta\varepsilon=722\,\text{cm}^{-1}$. 
In the Cartesian case, the missing $100\,\text{cm}^{-1}$ are recovered by $\Delta D_{kk}$, which contains the derivatives along the translations and rotations of the classical nuclei, since by symmetry the bend motion does not couple to the C--N stretch through $d_{0k}$. 
The numerical values of these cannot be compared directly, since they are derivatives with respect to different classical coordinates, and their values depend on what is already contained in $\hat H_0$.
Still, within the NOVA framework both bends then agree to within $1\,\text{cm}^{-1}$~($721.4$ and $722.1\,\text{cm}^{-1}$).
This confirms that even though the excitation energies of the quantum subsystem depend on the choice of coordinates, the final frequencies are physically meaningful.

\subsection{Reducing the Numerical Effort}
\label{sec:effort}

The most expensive part of the NOV(PT2) calculations is solving the coupled-perturbed response equations for $D_{kk'}$, which has to be repeated at every displaced geometry 
to calculate derivatives of the NACs by finite differences.
Note that the computational cost of the Hessian of $\varepsilon_0(Q)$ is lower because it only requires the response of the ground state, rather than for each fundamental excited state.
We therefore propose a simple approximation, called NOV(PT2)--N, in which the third and fourth derivatives of $\varepsilon_0(Q)$ are computed explicitly (along with the second derivatives of $\Delta\varepsilon_k$), but that the NACs are approximated by constants calculated at $Q_0$.
This does not change the scaling with the number of classical coordinates, but may significantly reduce the prefactor.
As we discuss in Sec.~\ref{sec:results},
we find that this approximation
has only a small effect on the NOV(PT2) fundamentals in many cases.
 
\section{Results}
\label{sec:results}

Table~\ref{tab:cartresults} compares the fundamental frequencies of \ce{HCN}, \ce{FHF-}, \ce{CHF3}, \ce{(HF)_2}, and \ce{CHD3} obtained with all methods presented previously: the fully harmonic approximation, NEO(V), NOVA, NOV(PT2) with and without the expansion of the NACs, and conventional VPT2.
These are compared with numerically exact quantum-dynamics results, which are taken from the publications of the respective PESs,\autocite{vanmourik2001,cornaton2016,egorov2026,huang2019,wang2014} except for \ce{HCN}, where we performed a converged full-dimensional calculation in Jacobi coordinates.
In all cases, a single hydrogen atom forms the $q$-space.
For \ce{(HF)_2}, the hydrogen atom forming the hydrogen bond %
was chosen.
In NOV(PT2)--N, $\varepsilon_0$ and $\Delta\varepsilon_k$ are expanded to fourth and second order, respectively, whereas all couplings (i.e., $d_{kk'}$, $D_{00}$, $\Delta D_{kk'}$, and $\ell^\alpha_{ij}$) are held fixed at their values at $Q_0$.
In Cartesian coordinates, both NOV(PT2) variants include the rotational terms of Sec.~\ref{sec:rotation}, including the first-order term $\mu^{(1)}_{\alpha\beta}$ of the inverse inertia tensor, which are computationally inexpensive to compute.
VPT2 denotes a conventional all-atom perturbative calculation on the same PESs in rectilinear normal coordinates, including Coriolis coupling and accounting for Fermi resonances where present.\autocite{mills1972,barone2005}

NOVA and NEO(V) both use the exact excitation energies of the quantum subsystem at $Q_0$ together with a harmonic expansion of $\varepsilon_0(Q)$, but differ in their treatment of the couplings between the two subsystems.
Their mean absolute errors (MAE) are similar and substantially lower than that of the fully harmonic approximation.
Except for \ce{FHF-}, which is discussed below, the X--H stretch of the hydrogen atom in the $q$-space is already well described at this level.
In particular, for these molecules, NOVA is within 10~cm$^{-1}$ of the exact value, compared with 120 to 150~cm$^{-1}$ in the harmonic approximation.
The larger remaining errors of NOVA occur in the other modes and are reduced by NOV(PT2), as discussed below.

In general, extending NOVA to NOV(PT2) reduces the MAE by a factor of about 3 to 30 and yields single-digit MAEs for all molecules except \ce{(HF)_2}.
The similarity between NOV(PT2) and NOV(PT2)--N shows that much of the improvement over NOVA is already obtained by expanding $\varepsilon_0$ and $\Delta\varepsilon_k$ with constant NACs and the rotational terms.
Including the series expansion of the NACs improves the results for \ce{FHF-} and \ce{CHD3}, but appears to deteriorate them for \ce{CHF3} and \ce{(HF)_2}, which is surely due to a fortuitous cancellation of errors in NOV(PT2)--N\@.
In the following, we first discuss \ce{FHF-} and \ce{HCN}, for which NOV(PT2) improves most on VPT2, together with the comparison of Cartesian and Jacobi coordinates for \ce{HCN}, then the Fermi resonances in \ce{CHD3} and \ce{CHF3}, and finally the soft intermolecular modes of \ce{(HF)_2}.

In \ce{FHF-}, the excitation energy of the asymmetric proton stretch strongly depends on the \ce{F-F} distance, so that its value at $Q_0$ is a poor approximation.
Accordingly, NOVA overestimates the asymmetric stretch by 190~cm$^{-1}$, whereas NOV(PT2)--N, which includes the dependence of $\Delta\varepsilon_k$ on the \ce{F-F} distance, reduces this error to 16~cm$^{-1}$, and the expansion of the NACs reduces it further to 13~cm$^{-1}$.
In contrast, conventional VPT2 overestimates this mode by 535~cm$^{-1}$, in line with the known difficulties of perturbative treatments of strong hydrogen bonds,\autocite{hansen2021,ma2025,xu2021} which results in an MAE of 192~cm$^{-1}$, compared with 5.2~cm$^{-1}$ for NOV(PT2).
In this way, we show how to resolve the large errors also observed in this system from NEO(V) calculations,\autocite{yang2019} which was originally blamed on the failure of DFT, but we now understand also involves a significant error due to the neglect of anharmonicity of the classical atoms.
Similarly, for the less dramatic case of \ce{HCN}, NOV(PT2) is also more accurate than conventional VPT2, with an MAE of 1.1 compared with 5.9~cm$^{-1}$, mainly due to the bend and the C--H stretch.

In principle, one can alternatively use curvilinear coordinate systems to better decouple the different motions, as is also occasionally exploited in VPT2 calculations.\autocite{mendolicchio2022}
We computed frequencies for HCN using both Cartesian and Jacobi coordinates and found very similar results in each case, with MAEs of $1.1$ and $0.7~\text{cm}^{-1}$ for NOV(PT2).
Both calculations are converged to the precision reported, and the small differences arise because the choice of coordinates redistributes contributions between $\hat H_0$ and the couplings (Sec.~\ref{sec:curvilinear}), so that the truncated mapping and the perturbative treatment neglect different terms.
Although the Jacobi coordinates slightly improve the NOV(PT2) results, the gain is small in this case.
Nonetheless, the flexibility to choose an appropriate coordinate system
might be useful in future studies, especially for systems where a reasonable Cartesian grid is hard to define or where a specialized coordinate system can enable a significantly more efficient implementation.

Fermi resonances can occur either between states built from the normal modes of NOVA or between states of the quantum subsystem itself, and can be treated within our formalism, as illustrated by \ce{CHD3} and \ce{CHF3}, respectively.
In \ce{CHD3}, the \ce{CD3} asymmetric stretch is in resonance with the combination bands $\nu_5+\nu_6$ and $\nu_3+\nu_5$, which both lie within $18~\text{cm}^{-1}$ of it at the NOVA level.
Since these states couple to the asymmetric stretch and lie within the threshold of 20~cm$^{-1}$, they are treated as a quasi-degenerate group in NOV(PT2) (see the Supporting Information), analogously to VPT2.\autocite{barone2005,franke2021}
Additionally adding the expansion of the NACs raises this mode by 8~cm$^{-1}$ to 2249.5~cm$^{-1}$, in close agreement with %
the exact result (2250.7~cm$^{-1}$).

In \ce{CHF3}, all fundamentals except the C--H stretch are within $3~\text{cm}^{-1}$ of the exact results with both NOV(PT2) variants, whereas NOV(PT2)--N and NOV(PT2) overestimate the C--H stretch by $9$ and $19~\text{cm}^{-1}$, respectively.
The main reason for the remaining deviation is a Fermi resonance within the quantum subsystem, which is not fully treated within our method. 
The C--H stretching state is about $330~\text{cm}^{-1}$ above the $A_1$ component of the overtone of the \ce{HCF} bend and contains about 10\% bending character.
The mapping of Sec.~\ref{sec:novasd} is constructed only from the ground state and the fundamental excitations and thus includes the couplings $d_{kk'}$ between the mixed C--H stretching state and the bend fundamentals, 
but neglects the direct couplings to the overtone states.
In NOV(PT2), $d_{kk'}$ raises the C--H stretch by about $12~\text{cm}^{-1}$, of which about $8~\text{cm}^{-1}$ are due to the small component of the overtone in this state.
A second-order estimate of the remaining neglected couplings to the states with dominantly overtone character lowers the C--H stretch by about 9~cm$^{-1}$ (see the Supporting Information), which would bring NOV(PT2)--N to within about $1~\text{cm}^{-1}$ of the exact result.
The remaining difference between the two NOV(PT2) variants stems mainly from the second derivative of $\Delta D_{kk}$ of the C--H stretch, which raises it by 11~cm$^{-1}$.
It is thus clear that there are a number of terms that may raise or lower the energies,
and that a systematic treatment of this Fermi resonance would require the complete set of normal-ordered terms of the mapping discussed in Sec.~\ref{sec:novasd}, which we leave to future work.

\ce{(HF)_2} is the most demanding case considered here.
Its intermolecular modes have low frequencies of 125 to 480~cm$^{-1}$ and large amplitudes.
Another complication is that \ce{(HF)_2} is known to exhibit a ground-state tunneling splitting of 0.66~\text{cm}$^{-1}$ \autocite{Quack1995DMC}, which cannot be treated using our local vibrational analysis.
However, as the splitting is so small, we will ignore its effect.
Therefore, for the geared bend~($\nu_5$), which is the tunneling coordinate, we report the averaged value of the tunneling-split levels $2\nu_5$ and $3\nu_5$ and compare it with the single-well fundamental computed by NOVA and NOV(PT2)\@.
Surprisingly, including the Taylor-series expansions of the NACs into NOV(PT2) shifts the soft modes by up to $14~\text{cm}^{-1}$ and lowers the bonded F--H stretch by $39~\text{cm}^{-1}$, which actually increases the MAE from 8.1 to 15.3~cm$^{-1}$.
For the anti-geared bend, the first-order terms in the expansions of $d_{0k}$, $D_{00}$, and $\Delta D_{kk'}$ contribute $+25$, $-14$, and $-26~\text{cm}^{-1}$, respectively, as obtained by omitting them one at a time (see the Supporting Information), and partly cancel, whereas the shift of the bonded F--H stretch is almost entirely due to the second derivative of $\Delta D_{kk}$, which lowers it by $41~\text{cm}^{-1}$.
Future work will investigate if there are terms which are currently neglected that should be added in order to further improve these results,
or whether the better agreement of NOV(PT2)--N is simply a result of a fortuitous cancellation of errors.

Overall, the NOV(PT2) methods provide the most reliable predictions.
They show systematic improvements over the harmonic approximation of NOVA and NEO(V),
and fix the most dramatic errors of conventional VPT2 in \ce{FHF-}.
However, there is still small room for improvement by adding extra terms to correctly treat Fermi resonances.

\afterpage{%
\begin{landscape}
\begin{table*}
\caption{Calculated vibrational fundamentals and their mean absolute errors~(MAE) with respect to the exact results, in cm$^{-1}$. All NOV(PT2) calculations include the rotational terms of Sec.~\ref{sec:rotation}.}
\label{tab:cartresults}
\begin{tabular}{llrrrrrrr}
\toprule
molecule& assignment                              & harmonic & NEO(V) & NOVA & NOV(PT2)--N & NOV(PT2) & VPT2 &  exact \\
\midrule
HCN    & bend ($e$)                              &  733.2 &  723.7 &  721.4 &  717.6 &  716.8 &  728.4 &  718.9 \\
       & C--N stretch                            & 2129.2 & 2126.7 & 2123.2 & 2102.1 & 2100.9 & 2100.0 & 2100.6 \\
       & C--H stretch                            & 3440.7 & 3307.3 & 3313.0 & 3308.6 & 3308.5 & 3300.0 & 3307.7 \\
       & MAE                                     &   58.6 &   10.5 &   10.2 &    1.2 &    1.1 &    5.9 &        \\
\midrule
HCN, Jacobi& bend ($e$)                              &  733.2 &  724.7 &  722.1 &  717.9 &  717.9 &     -- &  718.9 \\
       & C--N stretch                            & 2129.2 & 2126.0 & 2123.0 & 2101.5 & 2101.6 &     -- & 2100.6 \\
       & C--H stretch                            & 3440.7 & 3308.0 & 3312.1 & 3307.6 & 3307.6 &     -- & 3307.7 \\
       & MAE                                     &   58.6 &   10.5 &   10.0 &    0.7 &    0.7 &     -- &        \\
\midrule
FHF$^-$& F--F sym.\ stretch                      &  635.1 &  594.6 &  594.6 &  586.0 &  586.7 &  554.7 &  584.6 \\
       & F--H bend ($e$)                         & 1323.9 & 1292.6 & 1293.0 & 1285.7 & 1285.7 & 1275.8 & 1286.7 \\
       & F--H asym.\ stretch                     & 1138.4 & 1512.7 & 1519.7 & 1346.0 & 1342.6 & 1865.3 & 1330.0 \\
       & MAE                                     &   93.1 &   66.2 &   68.7 &    6.1 &    5.2 &  192.1 &        \\
\midrule
CHF$_3$& FCF scissor ($e$)                       &  513.6 &  513.2 &  513.1 &  507.7 &  507.7 &  507.6 &  507.8 \\
       & CF$_3$ sym.\ deformation                &  707.7 &  707.8 &  708.4 &  700.7 &  700.8 &  700.0 &  700.0 \\
       & CF$_3$ sym.\ stretch                    & 1159.1 & 1156.7 & 1158.8 & 1143.1 & 1143.3 & 1140.0 & 1140.4 \\
       & CF$_3$ asym.\ stretch ($e$)             & 1185.3 & 1179.7 & 1179.6 & 1156.5 & 1156.6 & 1155.9 & 1156.9 \\
       & HCF bend ($e$)                          & 1413.5 & 1390.9 & 1389.7 & 1377.0 & 1376.8 & 1375.8 & 1378.2 \\
       & C--H stretch                            & 3164.7 & 3027.5 & 3033.6 & 3049.0 & 3058.9 & 3034.7 & 3039.7 \\
       & MAE                                     &   36.8 &   12.8 &   12.1 &    2.4 &    4.1 &    1.5 &        \\
\midrule
(HF)$_2$& F--F stretch ($\nu_4$)                  &  160.4 &  150.9 &  151.6 &  116.6 &  112.9 &  122.2 &  126.4 \\
       & geared bend ($\nu_5$)                   &  216.8 &  196.5 &  198.3 &  165.1 &  170.6 &  162.5 &  166.0 \\
       & out-of-plane bend ($\nu_6$)             &  460.4 &  405.6 &  428.6 &  405.6 &  402.8 &  401.1 &  413.7 \\
       & anti-geared bend ($\nu_3$)              &  566.5 &  485.4 &  509.7 &  472.6 &  458.6 &  445.5 &  481.4 \\
       & bonded F--H stretch ($\nu_2$)           & 4021.4 & 3851.3 & 3864.5 & 3882.0 & 3842.8 & 3854.7 & 3871.7 \\
       & free F--H stretch ($\nu_1$)             & 4102.5 & 4118.9 & 4103.2 & 3920.9 & 3919.9 & 3916.7 & 3931.4 \\
       & MAE                                     &   89.6 &   45.8 &   46.6 &    8.1 &   15.3 &   14.6 &        \\
\midrule
CHD$_3$& CD$_3$ sym.\ deformation ($\nu_3$)      & 1023.6 & 1018.6 & 1018.7 & 1004.8 & 1004.9 & 1005.1 & 1004.0 \\
       & CD$_3$ asym.\ deformation ($\nu_6$, $e$) & 1054.6 & 1053.3 & 1053.2 & 1035.1 & 1036.1 & 1036.2 & 1035.5 \\
       & C--H bend ($\nu_5$, $e$)                & 1321.6 & 1302.8 & 1302.4 & 1296.2 & 1293.2 & 1293.0 & 1292.4 \\
       & CD$_3$ sym.\ stretch ($\nu_2$)          & 2193.2 & 2191.8 & 2191.8 & 2145.6 & 2145.3 & 2147.2 & 2142.8 \\
       & CD$_3$ asym.\ stretch ($\nu_4$, $e$)    & 2339.9 & 2338.6 & 2338.6 & 2241.6 & 2249.5 & 2248.7 & 2250.7 \\
       & C--H stretch ($\nu_1$)                  & 3133.9 & 2999.4 & 2998.3 & 2995.0 & 2993.4 & 2991.2 & 2992.9 \\
       & MAE                                     &   58.1 &   31.0 &   30.8 &    3.2 &    1.1 &    1.7 &        \\
\bottomrule
\end{tabular}
\end{table*}
\end{landscape}}

\section{Conclusions and Outlook}
\label{sec:conclusions}
We have presented the Nonadiabatic Oscillator-based Vibrational Analysis~(NOVA) method, in which the molecular Hamiltonian is rewritten in the adiabatic basis of a quantum subsystem, whose ground state and fundamental excitations are then mapped onto bosonic ladders, one for each fundamental.
The resulting Hamiltonian can be solved in a harmonic approximation or further treated perturbatively in its extension NOV(PT2).
In the special case of a displaced harmonic oscillator, NOVA is equivalent to the NEO(V) approach, but in general treats the couplings differently.
NOVA describes the X--H stretch of the quantum hydrogen atom to within 10~cm$^{-1}$ for \ce{HCN}, \ce{CHF3}, \ce{CHD3}, and \ce{(HF)_2}, but not for the strongly coupled proton of \ce{FHF-}.
NOV(PT2) then adds the anharmonicity of the $Q$-space, the dependence of the excitation energies and couplings on $Q$, and the rotational-coupling terms, and reproduces the exact fundamentals of \ce{HCN}, \ce{CHF3}, and \ce{CHD3} with MAEs of less than 5~cm$^{-1}$.
It also describes the proton stretch of \ce{FHF-} to within 13~cm$^{-1}$, whereas conventional VPT2 overestimates it by 535~cm$^{-1}$.
The largest remaining errors occur for \ce{(HF)_2}, in particular for the bonded \ce{F-H} stretch and the anti-geared bend.
With constant NACs, NOV(PT2)--N already reaches single-digit MAEs for all systems studied here and thus provides an accurate and computationally cheaper alternative (Sec.~\ref{sec:effort}).

Several extensions can further improve the accuracy.
The mapping of the ground state and the fundamentals could be extended for cases in which a Fermi resonance couples a fundamental to an overtone of the quantum subsystem.
This could be achieved by including the further normal-ordered terms of the mapping mentioned in Sec.~\ref{sec:novasd}, for which the overtones of the quantum subsystem need to be calculated and assigned.
Initial tests confirmed that this improves the results for the case of the C--H stretch of \ce{CHF3}, but would require more work for a systematic implementation across all systems.
Additionally, the second derivative of $\Delta D_{kk}$ of the X--H stretch, which has a strong influence on the C--H stretch of \ce{CHF3} and the bonded \ce{F-H} stretch of \ce{(HF)_2}, deserves further investigation.
A further direction for improvement is the treatment of soft, large-amplitude classical modes such as those in \ce{(HF)_2}.
For these, the mapped Hamiltonian could be solved with a vibrational self-consistent field~(VSCF) approach\autocite{chaban1999} instead of perturbatively, which requires an expansion of energies and couplings that remains accurate over the large amplitudes of these modes.
Since the mapped Hamiltonian is equivalent to an ordinary vibrational problem, established techniques can be employed to solve it.

Since an explicit solution of the anharmonic eigenproblem is only required for the hydrogen atom, while the remaining degrees of freedom are treated by a harmonic or perturbative expansion of the mapped Hamiltonian, the NOVA approach is well suited for targeting single \ce{X-H} modes in molecules that are too large for a variational quantum treatment. 
A natural application is the hydrogen-bonded \ce{O-H} stretch of water in monohydrates of organic molecules, which was the target of the HyDRA blind challenges.\autocite{fischer2022,fischer2023,bodecker2026}
In this case, the donor hydrogen atom would form the $q$-space and the remainder of the complex the $Q$-space. 
Similarly to the partitioning into primary and spectator modes in VPT2,\autocite{barone2026} the perturbative treatment could then be restricted to the classical modes that couple to the target mode.

In future work, NOVA will be extended to several quantum atoms, for which MCTDH in suitable curvilinear coordinates could provide an efficient solution of the resulting higher-dimensional quantum problem.
These extensions will broaden the applicability of NOVA to larger molecules and to problems with several strongly anharmonic degrees of freedom.

In principle, the quantities entering NOVA could instead be obtained directly from the NEO framework by incorporating the electrons into the quantum subsystem.
The Hessian of $\varepsilon_0$ is available analytically,\autocite{schneider2021} $\Delta\varepsilon_k$ and its gradients follow from NEO-TDDFT within the accuracy of the underlying functional,\autocite{tao2021} and $D_{00}$ determines the diagonal Born--Oppenheimer correction of NEO.\autocite{schneider2019}
Nonadiabatic coupling vectors are already available for multistate NEO-DFT,\autocite{dickinson2024} while $\Delta D_{kk'}$ could be approximated by $-2d_{0k}\cdot d_{0k'}$, as for displaced harmonic oscillators (Eq.~\eqref{eq:neoreplacement} and Sec.~\ref{sec:novamd}).
In this way, one could avoid constructing a grid-based representation for the hydrogen atom
and enable the method to be applied directly without first needing to machine-learn a PES.

\appendix

\section*{Appendix: Orders of $\hbar$ in the Expansion}

The presented theory separates the mapped Hamiltonian $\mathcal{\hat H}$ into orders of $\hbar$. 
This separation defines the NOVA Hamiltonian, $\mathcal{\hat H}^{(0)}$, as well as the higher-order terms in NOV(PT2)\@.
In the following, the orders in $\hbar$ of the terms in the expansion are presented. %

In a similar way that $\hat{q}=\sqrt\frac{\hbar}{2}(\hat{a}+\hat{a}^\dagger)$ and $\hat{p}=-\mathrm{i}\sqrt\frac{\hbar}{2}(\hat{a}-\hat{a}^\dagger)$,
the operators $\hat{Q}$ and $\hat{P}$ are also of order $\mathcal{O}(\hbar^{1/2})$.
The orders in $\hbar$ of $\Delta\varepsilon$, $d_{01}$, $D_{00}$, and $\Delta D$ in the harmonic model can be inferred from Table~\ref{tab:harmonicconstants},
and as the leading order obviously does not change for an anharmonic quantum subsystem,
these results also apply more generally and are given in the last column of Table~\ref{tab:ptorders}.
Also, note that differentiating a function with respect to $Q$ does not change its order of $\hbar$.\autocite{zworski2012}
The rotational couplings $\ell_{0k}$ and $\ell_{kk'}$ of Sec.~\ref{sec:rotation} are of order $\hbar^{-1/2}$ and $\hbar^0$, respectively, so that $\hat L^{\text{f}}_\alpha$ is of order $\hbar^{1/2}$ and $\hat L^{\text{c}}_\alpha$ and $\hat\pi_\alpha$ are of order $\hbar$.
It is then straightforward to obtain the orders of each of the terms in Eq.~\eqref{eq:workingeq}, and the results are listed in Table~\ref{tab:hbar_terms}, together with the part of $\mathcal{\hat H}$ in which they first appear.

  \begin{table}
    \caption{Terms in the expansion of $\mathcal{\hat H}$ of Eq.~\eqref{eq:fullperturbedseries}, their leading orders in $\hbar$, and the part $\mathcal{\hat H}^{(n)}$ in which they appear.  Primes indicate derivatives with respect to $Q$.}
  \label{tab:hbar_terms}
  \centering
  \begin{tabular}{llll}
  \toprule
  origin & term & order & part \\
  \midrule
  kinetic & $\hat P^2/2M$ & $\hbar$ & $\mathcal{\hat H}^{(0)}$ \\
  \midrule
  $\varepsilon_0(\hat Q)$ & $\varepsilon_0(Q_0)$ & $\hbar^0$ & constant \\
   & $\tfrac12K_{00}(\hat Q-Q_0)^2$ & $\hbar$ & $\mathcal{\hat H}^{(0)}$ \\
   & $\tfrac16\varepsilon_0'''(\hat Q-Q_0)^3$ & $\hbar^{3/2}$ & $\mathcal{\hat H}^{(1)}$ \\
   & $\tfrac1{24}\varepsilon_0''''(\hat Q-Q_0)^4$ & $\hbar^2$ & $\mathcal{\hat H}^{(2)}$ \\
  \midrule
  $\tfrac12\tfrac{\Delta\varepsilon(\hat Q)}{\hbar}\,(\hat p^2+\hat q^2-\hbar)$ & $\tfrac12\tfrac{\Delta\varepsilon}{\hbar}\,(\hat p^2+\hat q^2-\hbar)$ & $\hbar^0\cdot\hbar=\hbar$ & $\mathcal{\hat H}^{(0)}$ \\
   & $\tfrac12\tfrac{\Delta\varepsilon'}{\hbar}\,(\hat Q-Q_0)\,(\hat p^2+\hat q^2-\hbar)$ & $\hbar^{3/2}$ & $\mathcal{\hat H}^{(1)}$ \\
   & $\tfrac14\tfrac{\Delta\varepsilon''}{\hbar}\,(\hat Q-Q_0)^2\,(\hat p^2+\hat q^2-\hbar)$ & $\hbar^2$ &  $\mathcal{\hat H}^{(2)}$ \\
  \midrule
  $\sqrt{2\hbar}\,d_{01}(\hat Q)\,\hat P\hat p/M$ & $\sqrt{2\hbar}\,d_{01}\,\hat P\hat p/M$ & $\hbar^{1/2}\cdot\hbar^{-1/2}\cdot\hbar^{1/2}\cdot\hbar^{1/2}=\hbar$ & $\mathcal{\hat H}^{(0)}$ \\
   & $\sqrt{2\hbar}\,d_{01}'\,(\hat Q-Q_0)\,\hat P\hat p/M$ & $\hbar^{3/2}$ &         $\mathcal{\hat H}^{(1)}$ \\
   & $\tfrac{\sqrt{2\hbar}}{2}\,d_{01}''\,(\hat Q-Q_0)^2\,\hat P\hat p/M$ & $\hbar^2$ & $\mathcal{\hat H}^{(2)}$ \\
  \midrule
  $-\tfrac{\hbar^2}{2M}D_{00}(\hat Q)$ & $-\tfrac{1}{2M}\hbar^2D_{00}$ & $\hbar^2\cdot\hbar^{-1}=\hbar$ & constant \\
   & $-\tfrac{1}{2M}\hbar^2D_{00}'\,(\hat Q-Q_0)$ & $\hbar^{3/2}$ & $\mathcal{\hat H}^{(1)}$ \\
   & $-\tfrac{1}{4M}\hbar^2D_{00}''\,(\hat Q-Q_0)^2$ & $\hbar^2$ &  $\mathcal{\hat H}^{(2)}$ \\
  \midrule
  $-\tfrac{1}{2M}\hbar\Delta D(\hat Q)\,(\hat p^2-\tfrac{\hbar}{2})$ & $-\tfrac{1}{2M}\hbar\Delta D\,(\hat p^2-\tfrac{\hbar}{2})$ & $\hbar\cdot\hbar^{-1}\cdot\hbar=\hbar$ & $\mathcal{\hat H}^{(0)}$ \\
   & $-\tfrac{1}{2M}\hbar\Delta D'\,(\hat Q-Q_0)\,(\hat p^2-\tfrac{\hbar}{2})$ & $\hbar^{3/2}$ & $\mathcal{\hat H}^{(1)}$ \\
   & $-\tfrac{1}{4M}\hbar\Delta D''\,(\hat Q-Q_0)^2\,(\hat p^2-\tfrac{\hbar}{2})$ & $\hbar^2$  & $\mathcal{\hat H}^{(2)}$ \\
  \midrule
  $d_{kk'}(\hat Q)\,\hat P(\hat q_k\hat p_{k'}-\hat q_{k'}\hat p_k)/M$ & $d_{kk'}\,\hat P(\hat q_k\hat p_{k'}-\hat q_{k'}\hat p_k)/M$ & $\hbar^0\cdot\hbar^{1/2}\cdot\hbar=\hbar^{3/2}$ & $\mathcal{\hat H}^{(1)}$ \\
   & $d_{kk'}'\,(\hat Q-Q_0)\,\hat P(\dots)/M$ & $\hbar^2$ & $\mathcal{\hat H}^{(2)}$ \\
  \midrule
  $\mathcal{\hat H}_\text{rovib}$ & $\frac{1}{2}\mu_\alpha\hat\pi_\alpha^2$ & $\hbar^2$ & $\mathcal{\hat H}^{(2)}$ \\
   & $-\frac{\hbar^2}{8}\mu_\alpha$ & $\hbar^2$ & constant \\
   & $\mu_\alpha\hat\pi_\alpha\hat L_{\alpha,\text{f}}^{(0)}$ & $\hbar\cdot\hbar^{1/2}=\hbar^{3/2}$ & $\mathcal{\hat H}^{(1)}$ \\
   & $\frac{1}{2}\mu_\alpha\{\hat\pi_\alpha,\hat L_{\alpha,\text{f}}^{(1)}\}$ & $\hbar\cdot\hbar=\hbar^2$ & $\mathcal{\hat H}^{(2)}$ \\
   & $\frac{1}{2}\{\hat\pi_\alpha,\mu^{(1)}_{\alpha\beta}\hat L_{\beta,\text{f}}^{(0)}\}$ & $\hbar\cdot\hbar^{1/2}\cdot\hbar^{1/2}=\hbar^2$ & $\mathcal{\hat H}^{(2)}$ \\
   & $\mu_\alpha\hat\pi_\alpha\hat L_{\alpha,\text{c}}^{(0)}$ & $\hbar\cdot\hbar=\hbar^2$ & $\mathcal{\hat H}^{(2)}$ \\
   & $\frac{1}{2}\mu_\alpha\{\hat\pi_\alpha,\hat\pi_{\alpha,\text{f}}\}$ & $\hbar\cdot\hbar=\hbar^2$ & $\mathcal{\hat H}^{(2)}$ \\
  \midrule
  $\mathcal{\hat H}_D$ & $\frac{1}{2}\mu_\alpha\{\hat L_{\alpha,\text{f}}^{(0)},\hat L_{\alpha,\text{c}}^{(0)}\}$ & $\hbar^{1/2}\cdot\hbar=\hbar^{3/2}$ & $\mathcal{\hat H}^{(1)}$ \\
   & $\frac{1}{2}\mu_\alpha\{\hat L_{\alpha,\text{f}}^{(1)},\hat L_{\alpha,\text{c}}^{(0)}\}$ & $\hbar\cdot\hbar=\hbar^2$ & $\mathcal{\hat H}^{(2)}$ \\
   & $\frac{1}{2}\mu_\alpha\{\hat L_{\alpha,\text{f}}^{(0)},\hat L_{\alpha,\text{c}}^{(1)}\}$ & $\hbar^{1/2}\cdot\hbar^{3/2}=\hbar^2$ & $\mathcal{\hat H}^{(2)}$ \\
    & $\frac{1}{2}\mu_\alpha(\hat L_{\alpha,\text{c}}^{(0)})^2_\text{deg}$ & $\hbar\cdot\hbar=\hbar^2$ & $\mathcal{\hat H}^{(2)}$ \\
   & $\frac{1}{2}\mu^{(1)}_{\alpha\beta}\{\hat L_{\alpha,\text{f}}^{(0)},\hat L_{\beta,\text{c}}^{(0)}\}$ & $\hbar^{1/2}\cdot\hbar^{1/2}\cdot\hbar=\hbar^2$ & $\mathcal{\hat H}^{(2)}$ \\
   & $\frac{1}{2}\mu_\alpha\{\hat\pi_{\alpha,\text{f}},\hat L_{\alpha,\text{c}}^{(0)}\}$ & $\hbar\cdot\hbar=\hbar^2$ & $\mathcal{\hat H}^{(2)}$ \\
   & $\frac{1}{2}\mu_\alpha\{\hat L_{\alpha,\text{f}}^{(0)},\hat\pi_{\alpha,\text{c}}\}$ & $\hbar^{1/2}\cdot\hbar^{3/2}=\hbar^2$ & $\mathcal{\hat H}^{(2)}$ \\
   \bottomrule
  \end{tabular}
  \end{table}

\section*{Supporting Information}
The Supporting Information contains the mapped Hamiltonian for multiple degrees of freedom, the molecular geometries and grids used in the calculations, as well as details of the implementations of the first- and second-order nonadiabatic couplings, the angular-momentum couplings, the numerical derivatives, and the treatment of degenerate and near-degenerate states.

\section*{Acknowledgements}
HH was supported by an ETH Zurich Postdoctoral Fellowship (25-2 FEL-020). 
Claude (Anthropic) was used to support parts of the implementation of numerical algorithms. %

\printbibliography[title=References]

\end{document}